\documentclass[11pt]{article}
\usepackage[sort&compress, round, semicolon, authoryear]{natbib}
\usepackage{graphicx, lscape}
\usepackage{graphics, color}
\usepackage{epsfig}
\usepackage{epstopdf}
\usepackage{wrapfig}
\usepackage{caption}
\usepackage{subcaption}
\usepackage{amsmath, amsthm, amssymb, amscd}
\usepackage{latexsym}
\usepackage{multirow} 
\usepackage{array}
\usepackage{color}
\usepackage{rotating}
\usepackage[hyphens]{url}
\usepackage[hidelinks]{hyperref}  
\usepackage{cleveref}
\usepackage{fullpage}
\usepackage{fancyvrb}
\usepackage{pdfpages}
\usepackage{fmtcount}
\usepackage[margin=3.3cm]{geometry}
\usepackage{verbatim}
\usepackage[english]{babel}
\usepackage[utf8]{inputenc}
\usepackage{tikz} 
\usetikzlibrary{arrows, decorations.pathmorphing, backgrounds, fit, positioning, shapes.symbols, chains}
\usetikzlibrary{decorations.markings}
\usepackage{lscape}
\usepackage{algpseudocode}
\usepackage{algorithm}
\usepackage{soul}
\usepackage{booktabs}
\usepackage{enumerate}
\usepackage{colortbl}
\long\def\comment#1{} 
\usepackage{booktabs}
\usepackage{yhmath}  %
\usepackage{mathtools}
\usepackage{rotating}
\usepackage{bm,upgreek}
\usepackage{mathrsfs}
\usepackage{changepage}
\usepackage{enumitem}
\usepackage{comment}
\usepackage[title,titletoc]{appendix}
\usepackage{accents}
\usepackage{chngcntr}
\newlength{\dhatheight}

\usepackage{stackengine}

\stackMath
\newcommand\tenq[2][1]{%
 \def\useanchorwidth{T}%
  \ifnum#1>1%
    \stackunder[0pt]{\tenq[\numexpr#1-1\relax]{#2}}{\scriptscriptstyle\sim}%
  \else%
    \stackunder[1pt]{#2}{\scriptscriptstyle\sim}%
  \fi%
}

\usepackage{xcolor}
\definecolor{jm}{rgb}{0.5, 0.1, 0.3}
\definecolor{jh}{rgb}{0.2, 0.1, 0.6}
\definecolor{dark_green}{rgb}{0.1, 0.5, 0.1}

\newcommand{\romnum}[1]{\lowercase\expandafter{\romannumeral #1\relax}}

\newtheorem{proposition}{Proposition}[]
\newtheorem{corollary}{Corollary}[]
\newtheorem{theorem}{Theorem}[]

\theoremstyle{definition}
\newtheorem{definition}{Definition}[]
\newtheorem{remark}{Remark}[]

\newtheorem{example}{Example}[]

\usepackage{mathtools}

\newcommand{\bdm}{\begin{displaymath}}
\newcommand{\edm}{\end{displaymath}}

\newcommand{\bs}{\boldsymbol}
\newcommand{\mc}{\mathcal}
\newcommand{\mr}{\mathrm}

\renewcommand{\baselinestretch}{1.5}
\newcommand\blfootnote[1]{%
  \begingroup
  \renewcommand\thefootnote{}\footnote{#1}%
  \addtocounter{footnote}{-1}%
  \endgroup
}

\usepackage{kotex}

\begin{document}

\begin{center}
{\Large\bf Node--Frequency Spectral Analysis of Multivariate Locally Stationary Graph Processes\par}
\vskip 7mm
{\large\sc Kyusoon Kim \\
    Department of Statistics and Actuarial Science, Soongsil University,\\
    Seoul 06978, Korea \\
    and\\
    Hee-Seok Oh$^{*}$\\
    Department of Statistics, Seoul National University,\\
    Seoul 08826, Korea}
\end{center}
\blfootnote{$^{*}$Corresponding author: heeseok@stats.snu.ac.kr}

\pagenumbering{arabic}

\vspace{-1em}
\begin{abstract}
We propose a formulation of multivariate locally stationary graph processes using node-varying graph filters with coefficients that vary smoothly across the graph. Based on this formulation, we introduce a node-frequency spectral matrix that jointly characterizes local second-order dependence across nodes and graph frequencies. To estimate this matrix, we construct a local graph periodogram from multiple independent realizations. We bound the frequency-leakage bias and the node-variation bias separately on finite graphs. For heat-kernel windows on growing graphs, we give conditions for uniformly vanishing bias and asymptotic uniqueness of the spectral matrix over selected node-frequency pairs. Under an additional uniform fourth-moment bound, we prove mean-square consistency and derive convergence rates as both the graph size and the number of realizations increase. A simulation study evaluates spectral estimation and examines how localization-window choice affects estimation error and its bias components. An analysis of task fMRI data shows node-frequency dependence across task conditions. We also introduce node-frequency principal component analysis and demonstrate its use on the same data.
\end{abstract}

\noindent%
{\it Keywords:} Graph signal processing; Local stationarity; Multivariate spectral analysis; Graph filters; Spectral estimation.
\vfill

\section{Introduction}

Spectral analysis provides a fundamental frequency-domain representation of the second-order dependence structure of stationary stochastic processes. For a stationary time series with a spectral density, the density is time-invariant and characterizes how variation is distributed across frequencies. In many applications, however, the dependence structure changes gradually over time. Locally stationary time series address this setting by replacing a time-invariant linear filter with a time-varying linear filter, and hence allowing the local spectral density to evolve smoothly with normalized time $u=t/T\in(0,1]$ \citep{priestley1965evolutionary,dahlhaus1997fitting,dahlhaus2000likelihood, dahlhaus2009empirical,dahlhaus2012locally}.

A closely related question arises for random signals observed on a graph—which can be viewed as random graph processes, i.e., stochastic processes indexed by graph nodes. This setting differs from time series, where measurements are observed on temporally related objects, in that the relationships among objects are encoded in a graph. Stationarity on graphs is defined with respect to a graph shift operator, which specifies a notion of shifting on the graph \citep{gavili2017shift}. For a stationary graph process, the second-order dependence structure is diagonalized by the graph Fourier basis derived from this operator \citep{Marques2017, Kim2025cross, kim2025graph}. Consequently, the second-order structure can be characterized in terms of graph spectra indexed by graph frequency. This framework is restrictive when the local dependence structure varies across regions of the graph. For example, a given graph frequency may contribute strongly to variation near one subset of nodes but only weakly near another. A single global spectral representation indexed solely by graph frequency cannot capture such node-specific behavior. To accommodate this, \citet{canbolat2024locally} introduced a formulation of locally stationary graph processes that uses smoothly varying combinations of stationary components. However, their formulation is limited to univariate graph processes.

\begin{figure}[!t]
    \centering
    \includegraphics[width=0.8\linewidth]{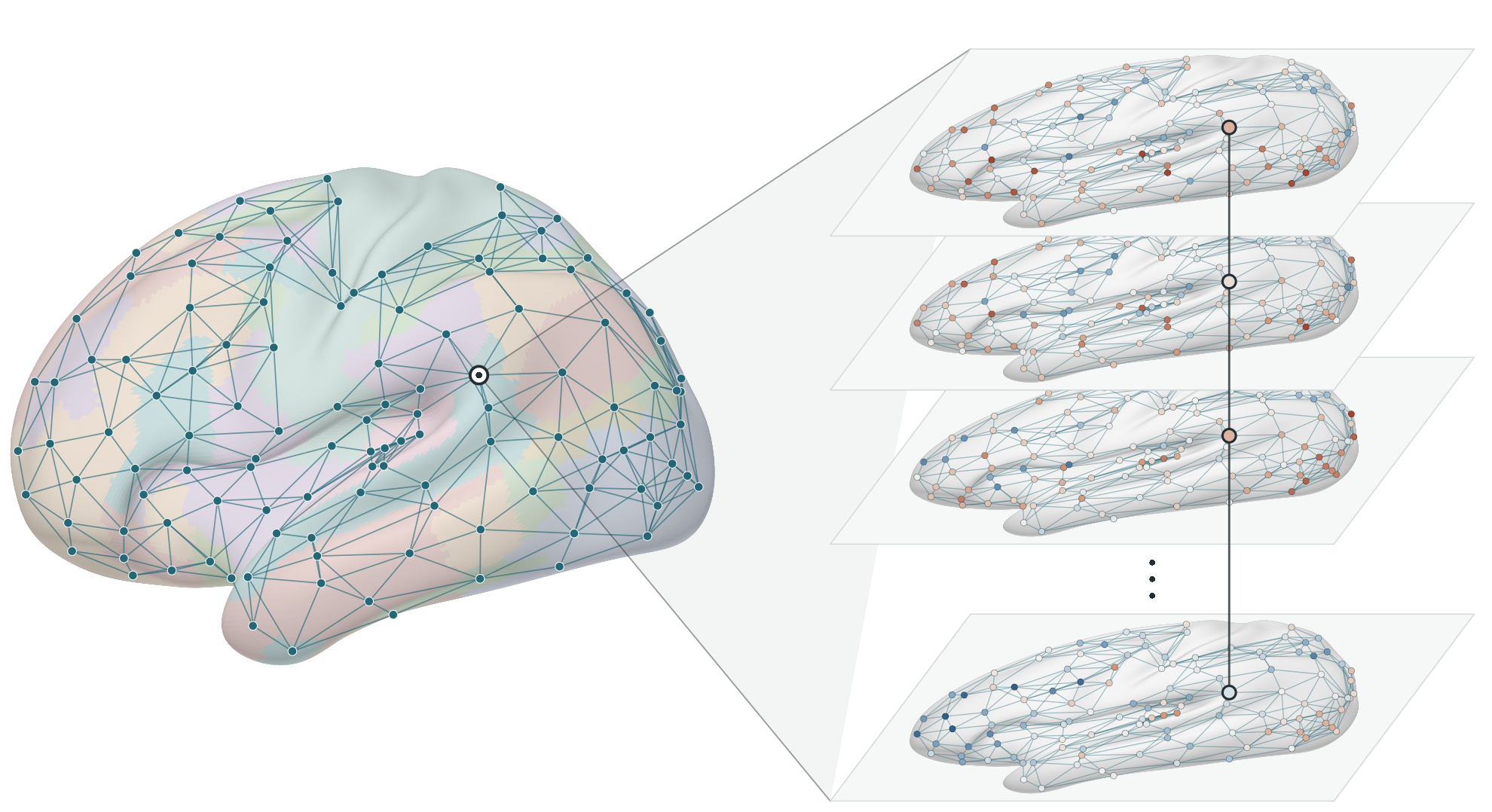}
    \vspace{-3mm}
    \caption{Task fMRI data as a multivariate graph signal. Each node of the brain network (left) carries a vector of responses to multiple task conditions (right). Shading on the cortical surface indicates the functional network membership \citep{ji2019mapping}.}
    \label{fig:graph_signal_expand}
\end{figure}

The need to jointly account for multivariate dependence and local variation arises, for example, in the analysis of task functional magnetic resonance imaging (fMRI) data in \Cref{sec:application}. Each participant provides response measurements for multiple task conditions across cortical regions \citep{ito2020cortical}, which we connect into a graph based on cortical geodesic proximity. With cortical regions as graph nodes and task conditions as component variables, each participant provides a vector of measurements at each node. These vectors form a multivariate graph signal, as illustrated in \Cref{fig:graph_signal_expand}. Because cortical regions are functionally specialized and organized into distinct functional networks (shaded in Figure~\ref{fig:graph_signal_expand}), task responses and their associations may differ across regions. These data raise the question of how associations between task responses vary across cortical regions and graph frequencies, which distinguish smooth from more rapidly varying patterns across the brain network. Addressing this question requires a node-frequency spectral description of both individual task responses and their cross-dependence that varies with node location.

Relevant approaches in graph signal processing provide a comprehensive description of signals across nodes and graph frequencies through window-based graph Fourier transforms \citep{shuman2012windowed} and vertex-frequency energy distributions \citep{stankovic2026vertex}. These representations characterize the spectral components or energy distributions of individual univariate graph signals. However, they do not explicitly specify population-level spectral quantities, nor do they account for cross-spectral dependencies among multiple components.

In this paper, we study multivariate graph processes whose spectral structure varies across nodes. We formulate these processes as multivariate locally stationary graph processes defined via node-varying graph filters. This construction parallels the time-varying filter representation of locally stationary time series. Within this framework, we introduce a node-frequency spectral matrix that jointly characterizes the local second-order structure encoded by this representation across nodes and graph frequencies. Unlike existing vertex-frequency representations and univariate locally stationary graph models, this matrix is a population-level quantity that captures both local power and cross-spectral dependence among components. To estimate this matrix, we construct normalized node-frequency atoms by multiplying a node-localization window centered at each node with a graph Fourier mode. Using these atoms, we build a local graph periodogram from multiple independent realizations to estimate the node-frequency spectral matrix. 

On a fixed graph, we decompose the estimation error into sampling error, frequency-leakage bias, and node-variation bias. We derive bounds on both bias components and show that, for a fixed window, increasing the number of independent realizations reduces sampling error without affecting the bias. For growing graphs, we use heat-kernel windows and provide sufficient conditions under which both bias components vanish uniformly over a specified set of node-frequency pairs. Under these conditions, two filter representations that yield the same covariance structure on each graph have asymptotically identical spectral matrices on this set. With an additional uniform fourth-moment bound, we establish mean-square consistency and derive convergence rates as both the graph size and the number of independent realizations increase. For Gaussian inputs, we further establish uniform consistency over the selected pairs under a suitable growth condition on the number of realizations.

Using a simulation study, we evaluate the estimation of node-varying spectral structure, compare the proposed estimator with a global estimator based on graph stationarity, and assess how localization-window choice affects estimation accuracy. We then apply the framework to task fMRI data and examine node-frequency coherence across task conditions. Finally, we introduce node-frequency principal component analysis as an application of the proposed spectral framework and illustrate its use with the same data.
The notation is summarized in \Cref{tab:notation}. Proofs and additional details of the task fMRI analysis are provided in the appendices, and the code used in this study is available at \url{https://github.com/qsoon/LSGP}.

\begin{table}[!t]
\centering
\caption{Main notation for the proposed spectral framework.}
\label{tab:notation}

\begingroup
\renewcommand{\baselinestretch}{1}
\small
\renewcommand{\arraystretch}{1.12}

\begin{tabular}{
    @{}
    p{0.29\linewidth}
    p{\dimexpr0.71\linewidth-2\tabcolsep\relax}
    @{}
}
\toprule
Notation & Description \\
\midrule

\multicolumn{2}{@{}l}{\textit{Graph and spectral model}}\\
\addlinespace[3pt]

$n$, $p$, $R$
& Numbers of nodes, component variables, and independent
realizations, respectively. \\

$L$, $(\lambda_\ell,v_\ell)$
& Graph Laplacian and its $\ell$th eigenvalue--eigenvector
pair. \\

$\mathrm{H}_{ab}^{\mathrm{nv}}$
& Node-varying graph filter from the $b$th white-noise
input to the $a$th component process. \\

$D(j,\lambda_\ell)$
& Node-dependent transfer matrix at node $j$ and
graph frequency $\lambda_\ell$. \\

$P(j,\lambda_\ell)$
& Node-frequency spectral matrix
$D(j,\lambda_\ell)D(j,\lambda_\ell)^\top$
for the specified filter representation. \\

\addlinespace[5pt]
\multicolumn{2}{@{}l}{\textit{Localization and estimation}}\\
\addlinespace[3pt]

$w_j$
& Localization window centered at node $j$, represented as an $n$-dimensional vector. \\

$\psi_{j,\ell}$
& Normalized node-frequency atom
$(w_j\odot v_\ell)/\|w_j\odot v_\ell\|_2$. \\

$Z^{(r)}(j,\ell)$
& Localized graph Fourier coefficient vector
for realization $r$. \\

$\hat P(j,\lambda_\ell)$
& Proposed local graph periodogram,
$\bar I_{\mathcal G,R}(j,\lambda_\ell)$,
averaged over $R$ realizations. \\

$M_w(j,\lambda_\ell)$
& Expectation of the proposed estimator,
$E[\hat P(j,\lambda_\ell)]$. \\

$\bar I_{\mathcal G,R}(\lambda_\ell)$
& Global graph periodogram, common to all nodes.\\

$s$, $N_{\mathrm{eff},j}(s)$
& Heat-diffusion time and effective number of nodes
covered by the window, respectively. \\

\addlinespace[5pt]
\multicolumn{2}{@{}l}{\textit{Frequency mixing and bias}}\\
\addlinespace[3pt]

$K_j(\ell,m)$
& Frequency-mixing weight
$|\gamma_j(\ell,m)|^2$,
where $\gamma_j(\ell,m)=v_m^\top\psi_{j,\ell}$,
with $\sum_m K_j(\ell,m)=1$. \\

$P_w^{\mathrm{mix}}(j,\lambda_\ell)$
& Frequency-weighted mixture
$\sum_m K_j(\ell,m)P(j,\lambda_m)$. \\

$B_{j\ell}^{\mathrm{freq}}$
& Frequency-leakage bias:
$P_w^{\mathrm{mix}}(j,\lambda_\ell)
-P(j,\lambda_\ell)$. \\

$B_{j\ell}^{\mathrm{node}}$
& Node-variation bias:
$M_w(j,\lambda_\ell)
-P_w^{\mathrm{mix}}(j,\lambda_\ell)$. \\

$\Delta_{j\ell}^{\mathrm{freq}}$
& Window-induced frequency spread
$\sum_m K_j(\ell,m)|\lambda_m-\lambda_\ell|$. \\

$\mathcal L_P$
& Maximum rate of variation of $P(j,\lambda)$
across graph frequencies. \\

$\delta$
& Upper bound on the graph variation of each
filter-coefficient vector. \\

\addlinespace[5pt]
\multicolumn{2}{@{}l}{\textit{Growing graphs}}\\
\addlinespace[3pt]

$\mathcal S_n$
& Set of selected node-frequency index pairs. \\

$R_n$, $s_n$
& Number of realizations and diffusion time at graph size $n$. \\

$\nu_n$
& Diverging sequence in the coefficient variation bound (\ref{ass:gg-coefficient-variation}). \\

$\kappa_{j\ell}$, $\bar\kappa_n$
& Ratio $\|v_\ell\|_\infty^2\|w_j\|_2^2/\|w_j\odot v_\ell\|_2^2$ and its maximum over $\mathcal S_n$. \\
\bottomrule
\end{tabular}
\endgroup
\end{table}

\section{From Time-Series Spectra to Graph Spectra}
\label{sec:ts2gs}

\subsection{Graph Signal Preliminaries} \label{sec:stat_GSP}

Let $\mc{G}=(\mc{V},\mc{E},A)$ be a connected, undirected, weighted graph with node set $\mc{V}=\{1,\ldots,n\}$, edge set $\mc{E}$, and a symmetric weighted adjacency matrix $A=(a_{ij})_{i,j=1}^{n}$ with nonnegative entries. The $(i,j)$th entry $a_{ij}$ represents the strength of the connection between nodes $i$ and $j$, with $a_{ij}=0$ indicating no connection.

A random graph process is a stochastic process indexed by the nodes of a fixed underlying graph $\mathcal{G}$. Let $(\Omega,\mathcal{F},\mathbb{P})$ be a probability space. A real-valued random graph process can be expressed as
\[
X:\Omega\times\mathcal{V}\longrightarrow\mathbb{R},
\]
where, for each node $j\in\mathcal{V}$, the mapping $X(\cdot,j):\Omega\to\mathbb{R}$ is a random variable. Equivalently, the process is a collection of node-indexed random variables $\{X(j):j\in\mathcal{V}\}$, which can be represented as an $n$-dimensional random vector, 
$
X=\bigl(X(1),\ldots,X(n)\bigr)^\top.
$
Throughout this paper, the underlying graph is assumed to be given rather than estimated, and a realization $x\in\mathbb{R}^n$ of a random graph process is referred to as a graph signal. As temporal dependence in time series is characterized by the ordering of time points and spatial dependence in spatial processes by spatial locations, the dependence structure of a random graph process is characterized by the underlying graph topology.

In statistical signal processing, the notion of shift is central to defining stationarity and spectral-domain representations. For time series, a shift corresponds to moving the time index forward or backward, and stationarity is characterized by the invariance of statistical properties under such shifts. In contrast, there is no unique notion of shift on an irregular graph. Graph nodes generally lack a natural ordering, and the irregular structure makes it unclear how to define a consistent shift direction across nodes. The number of neighbors may also vary from node to node \citep{segarra2018statistical}. The graph shift operator (GSO) generalizes the shift operation to graph signals by redistributing signal values according to the graph structure. The GSO underpins the definition of graph stationarity and the development of graph spectral analysis, as discussed in the remainder of this section and in \Cref{sec:spec_and_stationarity}.

There are various choices of GSOs \citep{Sandryhaila2013discrete, girault2015stationary, girault2015translation, dees2019unitary}. In this paper, we use the graph Laplacian as the GSO, a common choice for undirected weighted graphs, 
$
S=L \coloneqq D-A=V\Lambda V^\top,
$
where $D$ is the diagonal degree matrix, $V=(v_1\mid\cdots\mid v_n)$ is an orthogonal matrix, and $\Lambda=\operatorname{diag}(\lambda_1,\ldots,\lambda_n)$. Throughout this paper, we assume that $L$ has distinct eigenvalues, ordered as $0=\lambda_1<\lambda_2<\cdots<\lambda_n$, with $v_1 = (1,\ldots, 1)^\top/\sqrt{n}$. The graph Laplacian provides a natural choice of GSO for several reasons. First, it is determined directly by the graph topology via the weighted adjacency matrix $A$ and is therefore specified independently of the observed graph signals. Second, its eigensystem provides an interpretable notion of graph frequency. Specifically, for a unit-norm eigenvector $v_\ell$, let $v_\ell(i)$ denote its $i$th element. Then,
\[
v_\ell^\top L v_\ell
=
\frac{1}{2}\sum_{i,j}a_{ij}(v_\ell(i)-v_\ell(j))^2
=
\lambda_\ell,
\]
where the quadratic form measures the variation of $v_\ell$ across connected nodes. Hence, eigenvectors associated with smaller eigenvalues vary less across strongly connected nodes and represent smoother, lower-frequency graph patterns, whereas eigenvectors associated with larger eigenvalues exhibit greater variation and represent higher-frequency graph patterns. Therefore, we refer to $\lambda_\ell$ as the graph frequency and $v_\ell$ as its associated graph Fourier basis signal. This provides a meaningful interpretation of graph frequencies as coarse-to-fine patterns over the underlying graph topology. For more general normal GSOs, graph frequencies and associated Fourier bases can likewise be defined in terms of their eigendecompositions, with the frequencies interpreted using an appropriate measure of signal variation.

The graph spectral domain provides a spectral representation of graph signals complementary to the node domain, where signal values are directly observed. As in time-series signal processing, the graph Fourier transform (GFT) enables analysis in this spectral domain. Specifically, for an observed graph signal $x$, the GFT is defined as
$
\tilde{x} = (\tilde{x}(\lambda_1), \ldots, \tilde{x}(\lambda_n))^\top =V^\top x.
$
The $\ell$th element of $\tilde{x}$ is the graph Fourier coefficient corresponding to the graph frequency $\lambda_\ell$, which represents the contribution of the basis signal $v_\ell$ to $x$.

\subsection{Spectral Representation and Stationarity on Graphs} \label{sec:spec_and_stationarity}

In classical time-series analysis, the Wold decomposition implies that a zero-mean, purely nondeterministic, stationary process can be represented as the output of a linear time-invariant filter applied to a white noise process \citep{brockwell1991}. Specifically, the one-sided $\mathrm{MA}(\infty)$ representation is given by
\begin{equation} \label{eq:MA_infty}
    X_t=\sum_{j=0}^{\infty}\varphi(j)\epsilon_{t-j},
\end{equation}
where $\epsilon_t$ is a white noise process with unit variance and $\varphi(j)$ denotes the filter coefficients satisfying $\sum_{j=0}^{\infty}|\varphi(j)|^2<\infty$. The corresponding transfer function (frequency response) of the filter is given by the Fourier transform of its time-domain filter coefficients,
\begin{equation*}
    \Phi(\omega)=\sum_{j=0}^{\infty}\varphi(j)e^{-i\omega j}.
\end{equation*} 
This leads to the spectral representation
\begin{equation} \label{eq:stationary_spectral}
    X_t=\frac{1}{\sqrt{2\pi}}\int_{-\pi}^{\pi}\Phi(\omega)e^{i\omega t}d\xi(\omega),
\end{equation}
where $\xi(\omega)$ is an orthogonal increment process with $E[\lvert d\xi(\omega)\rvert^2]=d\omega$. The power spectral density is then given by
\[
f(\omega)= \frac{1}{2\pi} \lvert \Phi(\omega) \rvert^2.
\]
The time-invariant structure of the filter implies that the same filter response is applied across time points. 

Graph filters defined with respect to the graph shift operator can play an analogous role in representing stationary processes on graphs. Given the graph Laplacian $L=V\Lambda V^\top$, the (spectral) graph filter $\mr{H}$ is defined by
\[
\mr{H}=V\operatorname{diag}(\{h(\lambda_\ell)\}_{\ell=1}^n)V^\top,
\]
where $h(\lambda_\ell)$ denotes the frequency response associated with the $\ell$th graph Fourier basis signal. 
The filtered output of a graph signal $x$ is $\mr{H}x$. Consequently, the GFT of the filtered signal $\mr{H}x$ at graph frequency $\lambda_\ell$ is obtained by multiplying the GFT of $x$ at $\lambda_\ell$ by $h(\lambda_\ell)$; that is, $\widetilde{\mr{H}x} (\lambda_\ell) = h(\lambda_\ell) \tilde{x}(\lambda_\ell)$. Thus, a graph filter modifies each graph-frequency component of the input signal according to its corresponding frequency response.

Under appropriate conditions on the graph shift operator, a linear shift-invariant (LSI) graph filter can be represented as a polynomial in the graph shift operator \citep{Sandryhaila2013discrete}. For the graph Laplacian $L$, this representation is given by
\begin{equation} \label{eq:poly_laplacian}
    \mr{H} = \sum_{k=0}^{n-1}c_kL^k,
\end{equation}
so its frequency response is $h(\lambda_\ell) = \sum_{k=0}^{n-1}c_k \lambda_\ell^k$. In this paper, we consider this polynomial class of graph filters, which corresponds to the conventional LSI graph filters in graph signal processing.

Analogous to the filtered output representation of a stationary time series in \eqref{eq:MA_infty}, a zero-mean stationary graph process can be represented as
\begin{equation} \label{eq:graph_filter_output}
 X=\mr{H}\epsilon,
\end{equation}
where $\epsilon$ is a white graph process with identity covariance matrix and $\mr{H}$ is a graph filter with frequency response $h(\lambda_\ell)$ \citep{segarra2018statistical}. Using the graph Fourier representation of $\mr{H}$, the above equation can be expressed as
\begin{equation} \label{eq:gs_expansion}
    X = \sum_{\ell=1}^{n} h(\lambda_\ell)v_\ell\tilde{\epsilon}(\lambda_{\ell}),
\end{equation}
where $\tilde{\epsilon}(\lambda_{\ell})$ denotes the graph Fourier coefficient of $\epsilon$ at graph frequency $\lambda_\ell$. Equivalently, applying the GFT yields 
\begin{equation} \label{eq:gs_expansion_freq}
    \tilde{X}(\lambda_\ell) = h(\lambda_\ell)\tilde{\epsilon}(\lambda_{\ell}),
\end{equation}
where $\tilde{X}(\lambda_{\ell})$ is the graph Fourier coefficient of $X$ at the graph frequency $\lambda_\ell$.

The representation in (\ref{eq:gs_expansion}) directly corresponds to the spectral representation of stationary time series in (\ref{eq:stationary_spectral}). Specifically, the time-domain frequency response of the filter, $\Phi(\omega)$, corresponds to the graph-frequency response of the graph filter, $h(\lambda_\ell)$, while the Fourier basis functions $e^{i\omega t}/\sqrt{2\pi}$ correspond to the graph Fourier basis signals $v_\ell$. Accordingly, the time-series spectral density $f(\omega)=|\Phi(\omega)|^2/(2\pi)$ has its graph counterpart
\begin{equation*}
    p(\lambda_\ell)=|h(\lambda_\ell)|^2,
\end{equation*}
which is consistent with the graph power spectral density definitions used in previous studies \citep{kim2024principal, kim2025graph, Kim2025cross, Marques2017}.

Assuming the eigenvalues of the graph shift operator are distinct, the filter-based representation in (\ref{eq:graph_filter_output}) is equivalent to the condition that the covariance matrix of $X$ and the graph shift operator are simultaneously diagonalizable \citep{Marques2017}. This correspondence motivates defining graph stationarity as the compatibility between the second-order structure of graph signals and the spectral structure induced by the graph shift operator.

\subsection{Multivariate Stationary Spectral Representations}
\label{sec:multivariate_stationary}

The spectral representation of stationary processes naturally extends to multivariate settings. Let
$
\bs{X}_t=(X_{1t},\ldots,X_{pt})^\top
$
be a zero-mean, purely nondeterministic, $p$-variate stationary time series. In this case, the scalar filter coefficients $\varphi(j)$ in (\ref{eq:MA_infty}) are extended to a $p\times p$ filter matrix $\bs{\varphi}(j)$, and the white noise process $\epsilon_t$ is extended to a $p$-dimensional white noise process $\bs{\epsilon}_t$ with covariance matrix $\mathrm{I}_p$. Correspondingly, the frequency response $\Phi(\omega)$ in (\ref{eq:stationary_spectral}) becomes a $p\times p$ transfer matrix $\bs{\Phi}(\omega)$, and the orthogonal increment process $\xi(\omega)$ becomes $p$-dimensional. The multivariate counterparts of (\ref{eq:MA_infty}) and
(\ref{eq:stationary_spectral}) are therefore given by
\begin{equation} \label{eq:MA_infty_multi}
    \bs{X}_t=\sum_{j=0}^{\infty}\bs{\varphi}(j)\bs{\epsilon}_{t-j},~~~
    \bs{X}_t=\frac{1}{\sqrt{2\pi}}\int_{-\pi}^{\pi}\bs{\Phi}(\omega)e^{i\omega t}d\bs{\xi}(\omega).
\end{equation}
The corresponding spectral density matrix, whose diagonal entries are power spectral densities and whose off-diagonal entries are cross-spectral densities, is given by
\begin{equation} \label{eq:multi_time_psd}
    \bs{f}(\omega)=\frac{1}{2\pi}\bs{\Phi}(\omega)\bs{\Phi}(\omega)^H,
\end{equation}
where the superscript $H$ denotes the conjugate transpose. Thus, at each frequency $\omega$, the matrix $\bs{\Phi}(\omega)$ characterizes how the white noise inputs contribute to the frequency components of the observed variables, while $\bs{f}(\omega)$ describes the frequency-specific second-order dependence structure among the variables.

For the graph counterpart, we extend the scalar-valued graph process defined above by associating each node with a $p$-dimensional random vector, yielding a multivariate graph process. Let $X=(X_1 \mid \cdots \mid X_p) \in \mathbb{R}^{n \times p}$ denote a zero-mean $p$-variate stationary graph process, where each column $X_a\in\mathbb R^n$ is a component graph process and the $j$th row collects the $p$ random variables at node $j$. Analogous to the multivariate time-series representation, the components can be represented as
\begin{equation}
\label{eq:stationary-multivariate-graph-filter}
X_a
=
\sum_{b=1}^{p} \mr{H}_{ab}\epsilon_b,
\qquad a=1,\ldots,p,
\end{equation}
where $\epsilon_1,\ldots,\epsilon_p$ are mutually uncorrelated white graph processes with identity covariance matrices, and $\mr{H}_{ab}$ is a graph filter with frequency response $h_{ab}(\lambda_\ell)$. This formulation is consistent with the notion of multivariate stationarity for graph processes considered in
\cite{kim2024principal} and \cite{kim2025graph}. 

Define the frequency response matrix
\[
H(\lambda_\ell)
=
(h_{ab}(\lambda_\ell))_{a,b=1}^{p},
\]
which is the graph counterpart of the temporal frequency response matrix $\bs{\Phi}(\omega)$. Then, the graph Fourier coefficient vector of $X$ at graph frequency $\lambda_\ell$, $\tilde{X}(\lambda_\ell) = (\tilde{X}_1(\lambda_\ell),\ldots,\tilde{X}_p(\lambda_\ell))^\top$, satisfies
\begin{equation} \label{eq:multi_gs_freq}
    \tilde{X}(\lambda_\ell)
=
H(\lambda_\ell)\tilde{\epsilon}(\lambda_\ell),
\end{equation}
where $\tilde{\epsilon}(\lambda_\ell)
=
(\tilde{\epsilon}_1(\lambda_\ell),\ldots,\tilde{\epsilon}_p(\lambda_\ell))^\top$. This is the multivariate analog of (\ref{eq:gs_expansion_freq}).

Consequently, in parallel with the time-series spectral density matrix in (\ref{eq:multi_time_psd}), the graph spectral matrix, whose diagonal entries are graph power spectral densities and whose off-diagonal entries are graph cross-spectral densities, is given by
\begin{equation}
\label{eq:stationary-graph-spectral-matrix}
P(\lambda_\ell)
=
H(\lambda_\ell)H(\lambda_\ell)^\top .
\end{equation}
The matrix $P(\lambda_\ell)$ plays the role of the spectral density matrix $\bs{f}(\omega)$ in multivariate time-series analysis and characterizes the frequency-specific dependence structure among the component graph processes.

\subsection{The Global Graph Periodogram} \label{sec:periodogram_consistency}

The distinction between time-series and graph asymptotics can be understood through the raw periodogram, a direct estimator of the spectral density matrix. For a sample $\bs{X}_0,\ldots,\bs{X}_{T-1}$ from a zero-mean $p$-variate stationary time series, define the discrete Fourier transform coefficient
\[
\bs{d}_T(\omega_k)
=
\frac{1}{\sqrt{T}}
\sum_{t=0}^{T-1}\bs{X}_t e^{-i\omega_k t},
\qquad
\omega_k=\frac{2\pi k}{T},
\]
and the periodogram matrix
\[
\bs{I}_T(\omega_k)
=
\frac{1}{2\pi}
 \bs{d}_T(\omega_k)\bs{d}_T(\omega_k)^H.
\]
The periodogram is a raw estimator of the spectral density matrix $\bs{f}(\omega_k)$, but its variance does not generally vanish as $T\to\infty$. Consequently, the unsmoothed periodogram is not a consistent spectral estimator. The usual remedy is frequency smoothing. If $\bs{f}(\omega)$ varies smoothly with $\omega$, then nearby Fourier frequencies carry approximately the same second-order information. Because the grid spacing $2\pi/T$ tends to zero, an increasing number of periodogram ordinates can be averaged over a shrinking neighborhood around a target frequency. This frequency averaging reduces variance while controlling the bias induced by local averaging, yielding a consistent spectral estimator under suitable regularity conditions.

A key distinction between time-series and graph spectral estimation lies in the source of statistical replication. For a stationary time series, the autocovariance at lag $h$ can be estimated by pooling information from observation pairs separated by that lag within a single realization. Similarly, for a stationary spatial process, information from pairs of locations with the same spatial displacement can be pooled to estimate the corresponding covariance. On a general graph, however, there is no analogous canonical translation of nodes, and graph stationarity as defined above does not imply that node pairs at the same graph distance share the same covariance. Thus, graph stationarity alone does not provide a basis for pooling information across nodes as statistical replicates within a single realization.

Furthermore, unlike extending the observation period of a time series or adding sampling locations in the spatial domain, increasing the number of nodes in a graph requires specifying how the graph structure changes, including how new nodes connect to existing nodes. These changes affect the graph shift operator and its eigensystem. Consequently, an asymptotic analysis as the number of nodes increases requires additional assumptions on the graph sequence and the associated process models. In \Cref{sec:growing-graph-bias}, we study bias convergence along a sequence of growing graphs under conditions on the graph sequence, localization windows, and filter coefficients.

For spectral estimation, we consider a fixed-graph framework in which statistical replication is provided by independent realizations of the entire graph process. The graph and its associated shift operator are treated as given deterministic structures, while the graph signals are the random observations. Averaging across realizations then reduces sampling variability without changing the underlying graph or its graph-frequency grid. Specifically, for a zero-mean $p$-variate stationary graph process $X = (X_1 \mid \cdots \mid X_p)$, the graph spectral matrix at graph frequency $\lambda_\ell$ is $P(\lambda_\ell) = E[\tilde{X}(\lambda_\ell) \tilde{X}(\lambda_\ell)^\top]$ from (\ref{eq:multi_gs_freq}) and (\ref{eq:stationary-graph-spectral-matrix}). For a copy $X^{(r)}=\left(X_1^{(r)} \mid \cdots \mid X_p^{(r)}\right)$, the single-realization graph periodogram matrix is defined as
\[
I_{\mc{G}}^{(r)}(\lambda_\ell)
=
\tilde{X}^{(r)}(\lambda_\ell)
\tilde{X}^{(r)}(\lambda_\ell)^\top,
\]
where $\tilde{X}^{(r)}(\lambda_\ell)=(\tilde{X}_1^{(r)}(\lambda_\ell), \ldots, \tilde{X}_p^{(r)}(\lambda_\ell))^\top$ is the graph Fourier coefficient vector. The matrix $I_{\mc{G}}^{(r)}(\lambda_\ell)$ serves as a raw estimator of $P(\lambda_\ell)$. Given $R$ independent copies of the same graph process, $X^{(1)},\ldots,X^{(R)}$, we define the replicate-averaged graph periodogram by
\begin{equation}\label{eq:stationary_estimator}
    \bar I_{\mc{G},R}(\lambda_\ell) = \frac1R\sum_{r=1}^R I_{\mc{G}}^{(r)}(\lambda_\ell).
\end{equation}
Hereafter, we refer to this estimator as the global graph periodogram, which estimates a single spectral matrix at each graph frequency for the entire graph. Averaging across independent copies reduces the variance of each entry at a rate of $1/R$, provided that the corresponding variance is finite. This estimator coincides with the one introduced in \citet{Kim2025cross} and serves as a reference based on graph stationarity in the simulation study.
When only a single realization is available, one may construct multiple pseudo-realizations by applying different sets of node weights to the observed graph signal and average the resulting periodograms to estimate the global graph spectrum \citep{Marques2017,Kim2025cross, kim2024principal}.

\section{Multivariate Locally Stationary Graph Processes}
\label{sec:lsgp}

\subsection{Locally Stationary Time Series as the Motivating Analog}

Locally stationary time series provide a natural framework for extending stationary spectral analysis to settings in which the dependence structure varies gradually over time. A locally stationary process generalizes the stationary linear-filter representation in (\ref{eq:MA_infty_multi}) by allowing the filter coefficients to vary over time \citep{dahlhaus1997fitting, dahlhaus2000likelihood}.
Specifically, a zero-mean $p$-variate locally stationary process can be represented through the triangular array $\{\bs{X}_{t,T}\}$ as
\begin{equation} \label{eq:locally_stationary_ts}
    \bs{X}_{t,T}
= 
\sum_{j=-\infty}^{\infty}
\bs{\varphi}_{t,T}(j)\bs{\epsilon}_{t-j},
\end{equation}
where $\bs{\varphi}_{t,T}(j)\in\mathbb R^{p\times p}$ denotes a time-varying filter coefficient and $\bs{\epsilon}_t$ is a white noise process with covariance matrix $\mathrm{I}_p$. Here we allow a two-sided filter representation. The filter coefficients are assumed to vary smoothly with the normalized time $u=t/T\in(0,1]$, so that
$
\bs{\varphi}_{t,T}(j)\approx \bs{\varphi}(u,j).
$
The use of normalized time places observations from time series of different lengths on the same unit interval, allowing local stationarity to be interpreted as slow variation of the second-order structure with respect to $u$.

With the time-varying transfer matrix $\bs{\Phi}_{t,T}(\omega) = \sum_{s=-\infty}^{\infty} \bs{\varphi}_{t,T}(s)e^{-i\omega s}$, we can write (\ref{eq:locally_stationary_ts}) in spectral form as
\[
\bs{X}_{t,T}
=
\frac{1}{\sqrt{2\pi}}
\int_{-\pi}^{\pi}
\bs{\Phi}_{t,T}(\omega)e^{i\omega t}d\bs{\xi}(\omega).
\]
At normalized time $u$, $\bs{\Phi}_{t,T}(\omega)$ is approximated by $\bs{\Phi}(u,\omega) = \sum_{s=-\infty}^{\infty} \bs{\varphi}(u,s)e^{-i\omega s}$. The local spectral matrix at normalized time $u$ is then given by
\[
\bs{f}(u,\omega)
= \frac{1}{2\pi}\bs{\Phi}(u,\omega)\bs{\Phi}(u,\omega)^H .
\]
Thus, the transfer matrix determines the local second-order structure in the frequency domain. The locally stationary graph process developed below follows the same principle, replacing the smooth variation of time-varying filter coefficients over normalized time $u$ with a smooth variation of node-varying graph-filter coefficients over the graph, thereby allowing the local spectral structure to vary across nodes.

\subsection{Node-Varying Graph Filters and Local Stationarity on Graphs} \label{sec:locallystationary_gp}
We extend the stationary graph process framework by allowing the graph spectral response to vary across nodes. Motivated by the time-varying filter representation of locally stationary time series in (\ref{eq:locally_stationary_ts}), we employ the node-varying graph filters proposed in \cite{segarra2017optimal} to construct a locally stationary graph process. 

We define {\em a zero-mean $p$-variate locally stationary graph process} $X=(X_1 \mid \cdots \mid X_p) \in \mathbb{R}^{n \times p}$ via the representation
\begin{equation}
\label{eq:locally-stationary-multivariate-graph-filter}
X_a = \sum_{b=1}^{p} \mr{H}_{ab}^{\text{nv}}\epsilon_b, \qquad a=1,\ldots,p,
\end{equation}
where $\mr{H}_{ab}^{\text{nv}}$ denotes a node-varying graph filter. This extends (\ref{eq:stationary-multivariate-graph-filter}) by replacing the ordinary graph filters with node-varying graph filters. The node-varying graph filter is defined as
\begin{equation*}
\mr{H}_{ab}^{\mathrm{nv}} =
\sum_{k=0}^{n-1} \operatorname{diag} \left( c_{k,ab}^{(1)},\ldots,c_{k,ab}^{(n)} \right) L^k.
\end{equation*}
Compared with the ordinary graph filter in (\ref{eq:poly_laplacian}), this construction allows the scalar filter coefficient $c_k$ to vary across nodes by replacing it with the node-dependent diagonal matrix $\operatorname{diag}\left( c_{k,ab}^{(1)},\ldots,c_{k,ab}^{(n)} \right)$. 

To obtain a meaningful notion of local stationarity on graphs, we further require the node-varying filter coefficients to vary smoothly across the graph. For each $k,a,b$, we impose the graph-smoothness condition
\begin{equation} \label{eq:node-smoothness}
    \left(c_{k,ab}^{(1)}, \ldots, c_{k,ab}^{(n)}\right) L \left(c_{k,ab}^{(1)}, \ldots, c_{k,ab}^{(n)}\right)^\top \le \delta,
\end{equation}
where the left-hand side is the graph total variation described in \Cref{sec:stat_GSP}. 
A small $\delta$ limits rapid changes in the local filter coefficients across strongly connected nodes, providing a graph-domain analog of the slowly varying filter structure in locally stationary time series. The stationary multivariate graph process is recovered as a special case when the filter coefficients are constant across nodes, i.e., $c_{k,ab}^{(1)} = \cdots =c_{k,ab}^{(n)}$ for all $k, a, b$.

The proposed formulation is closely related to the locally stationary graph process model of \cite{canbolat2024locally}, which represents a locally stationary graph process as a smoothly varying combination of stationary graph-process components. When both models are defined with respect to the same graph shift operator, their model is a special case of the node-varying filter representation considered here. In addition, while their formulation is restricted to univariate graph processes, our model extends the notion of local stationarity to the multivariate setting.

\subsection{Node-Frequency Spectral Matrix} \label{sec:node-freq-spectral}

For the $p$-variate locally stationary graph process defined in (\ref{eq:locally-stationary-multivariate-graph-filter}), we introduce a node-frequency spectral matrix as a local extension of the global spectral matrix defined in (\ref{eq:stationary-graph-spectral-matrix}). This definition is motivated by a comparison of the frequency-domain representations of stationary and locally stationary graph processes.

For the $p$-variate stationary graph process $X$ defined in (\ref{eq:stationary-multivariate-graph-filter}), the $a$th component at node $j$ is given by
$
    X_a(j) = \sum_{b=1}^{p}u_j^\top \operatorname{diag}\left(h_{ab}(\lambda_1), \ldots, h_{ab}(\lambda_n)\right) \tilde{\epsilon}_b,~ a=1,\ldots, p,~ j=1,\ldots, n,
$
where $u_j^\top$ is the $j$th row of the graph Fourier basis matrix $V$ and $\tilde{\epsilon}_b$ is the graph Fourier coefficient vector of $\epsilon_b$. 
Similarly, for the locally stationary graph process defined in (\ref{eq:locally-stationary-multivariate-graph-filter}), we have
$
    X_a(j) = \sum_{b=1}^{p}u_j^\top \operatorname{diag}\left(d_{ab}^{(j)}(\lambda_1), \ldots, d_{ab}^{(j)}(\lambda_n)\right) \tilde{\epsilon}_b,~ a=1,\ldots, p,~ j=1,\ldots, n,
$
where $d_{ab}^{(j)}(\lambda_\ell) = \sum_{k=0}^{n-1} c_{k,ab}^{(j)} \lambda_\ell^k$ is the node-specific frequency response of the $(a,b)$th node-varying graph filter at node $j$.

In the stationary case, the graph spectral matrix is given by $P(\lambda_\ell) = H(\lambda_\ell)H(\lambda_\ell)^\top$, as in (\ref{eq:stationary-graph-spectral-matrix}), where $H(\lambda_\ell) = (h_{ab}(\lambda_\ell))_{a,b=1}^p$. This suggests replacing the transfer matrix $H(\lambda_\ell)$ with its node-dependent counterpart
\begin{equation*}
    D(j,\lambda_\ell) = \left(d_{ab}^{(j)}(\lambda_\ell)\right)_{a,b=1}^p.
\end{equation*}
Accordingly, we define the node-frequency spectral matrix as follows.

\begin{definition}[Node-frequency spectral matrix]
For a specified node-varying filter representation of the $p$-variate graph process $X$ in (\ref{eq:locally-stationary-multivariate-graph-filter}), the associated {\em node-frequency spectral matrix at node $j$ and graph frequency $\lambda_\ell$} is defined by
\begin{equation*}
P(j,\lambda_\ell) = D(j,\lambda_\ell)D(j,\lambda_\ell)^\top, \qquad j=1,\ldots,n, \quad \ell=1,\ldots,n.
\end{equation*}
\end{definition}

When $D(j,\lambda_\ell)$ is independent of $j$, the node-frequency spectral matrix reduces to the global graph spectral matrix $P(\lambda_\ell)$ in the stationary case.

\begin{example} [Illustration on a US sensor network] 
\Cref{fig:US_ex} illustrates a locally stationary graph process simulated on a graph constructed from the locations of $n=218$ sensors in the United States (US) \citep{kim2025quantile}. Two nodes are connected if either is among the other's six nearest neighbors according to great-circle distance, with each edge assigned a weight of one.
For illustration, we consider the univariate case ($p=1$) and generate $X=\mr{H}^{\mathrm{nv}}\epsilon$, where $\epsilon\sim N_n(0,\mathrm{I}_n)$. To obtain rapid local variation in the west and smooth local variation in the east, we combine a high-pass filter with a low-pass filter:
\begin{equation*}
    \mr{H}^{\mathrm{nv}} = (\mathrm{I}_n-\operatorname{diag}(\zeta_1,\ldots,\zeta_n))\frac{1}{\lambda_n}L+3\operatorname{diag}(\zeta_1,\ldots,\zeta_n)\left(\mathrm{I}_n-\frac{1}{\lambda_n}L\right)^{16},
\end{equation*}
where $\lambda_n$ is the largest graph frequency. The filter $L/\lambda_n$ has a frequency response of $\lambda/\lambda_n$, which increases from 0 to 1 with graph frequency, thereby suppressing low-frequency components while retaining high-frequency components. Conversely, $(\mathrm{I}_n-L/\lambda_n)^{16}$ has a frequency response of $(1-\lambda/\lambda_n)^{16}$, which decreases from 1 to 0, thereby retaining low-frequency components while suppressing high-frequency components. Here, $\zeta_j$ increases smoothly from zero in the west to one in the east, shifting the contribution from the high-pass filter to the low-pass filter. This construction yields a node-varying polynomial filter of degree 16.
The left panel of \Cref{fig:US_ex} shows a realization of the resulting process, with rapid changes between neighboring nodes in the western region and more gradual changes in the eastern region. The right panel displays the corresponding spectral structure: spectral power is concentrated toward high graph frequencies in the west and low graph frequencies in the east.

\begin{figure}[!t]
    \centering
    \includegraphics[width=0.9\linewidth]{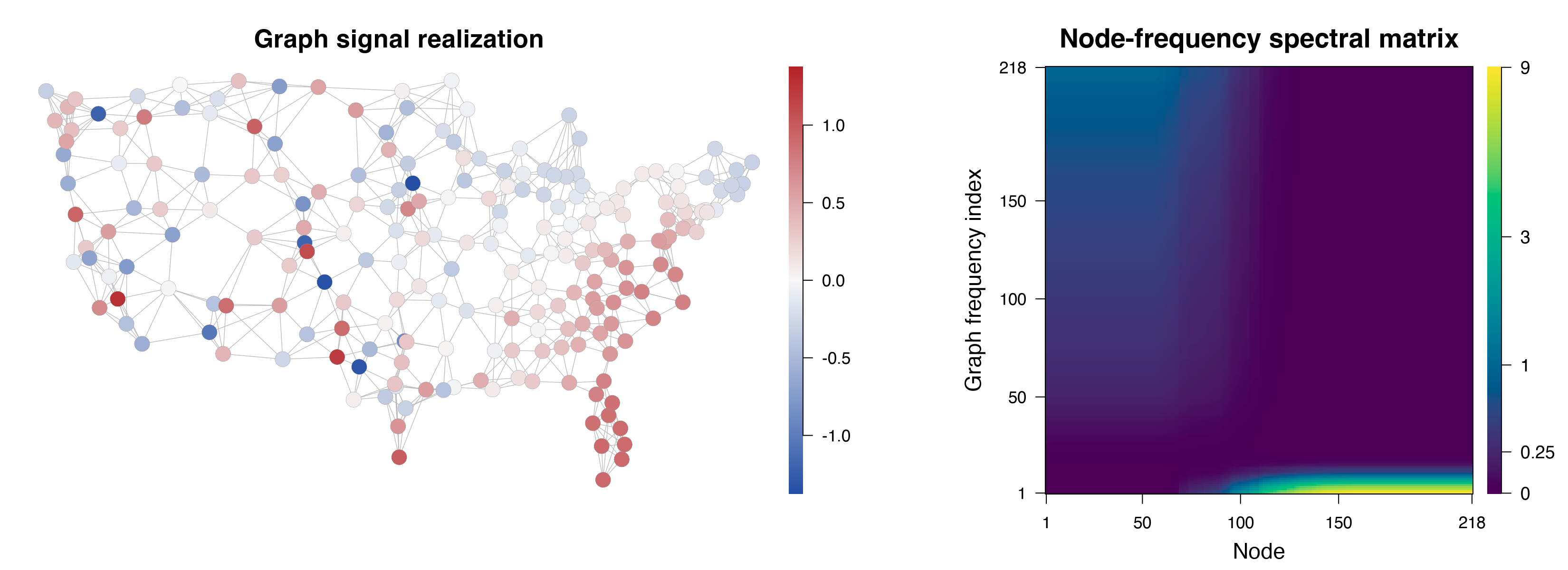}
    \vspace{-3mm}
    \caption{A realization of a locally stationary graph process on the US sensor network (left) and the corresponding node-frequency spectral density $P(j,\lambda_\ell)$ (right). In the right panel, nodes are ordered from west to east. The color scale uses a $\log_{10}(1+P)$ transformation, and the color bar is labeled with the original spectral values.}
    \label{fig:US_ex}
\end{figure}

\end{example}

\begin{remark} [Relation to vertex-frequency representations]
The proposed node-frequency spectral matrix should be distinguished from previously proposed vertex-frequency representations in graph signal processing. \citet{shuman2012windowed} introduced a windowed graph Fourier transform that represents an observed graph signal jointly over nodes and graph frequencies. The squared magnitudes of the transform coefficients form a vertex-frequency spectrogram. Window-free vertex-frequency energy distributions for univariate graph signals have also been developed by \citet{stankovic2026vertex}. 
However, these representations describe individual univariate graph signals, whereas the proposed $P(j,\lambda_\ell)$ is a population-level spectral matrix for a multivariate graph process, defined via the specified node-varying filter representation. It characterizes both the local power spectra of the individual components and the cross-spectra between them at each node-frequency pair. We estimate this matrix by averaging outer products of normalized, windowed graph Fourier coefficient vectors across independent realizations. In the univariate case, this reduces to averaging the squared magnitudes of the normalized coefficients. Our analysis relates the expectation of this estimator to $P(j,\lambda_\ell)$ and quantifies the resulting bias.
\end{remark}

\section{Local Node-Frequency Spectral Estimation}
\label{sec:estimation}

\subsection{The Local Graph Periodogram}
As discussed in \Cref{sec:periodogram_consistency}, statistical replication is provided by independent realizations of the graph process. We consider $R$ independent copies $X^{(1)},\ldots,X^{(R)} \in \mathbb{R}^{n \times p}$ of the zero-mean $p$-variate locally stationary graph process introduced in \Cref{sec:locallystationary_gp}. For a node $j$, let $w_j\in\mathbb{R}^n$ denote a node-localization window centered at $j$, with the window choice discussed in \Cref{sec:window-choice}. For each graph frequency $\lambda_\ell$ under consideration, we assume $w_j\odot v_\ell\neq \bs{0}$, where $\odot$ denotes the elementwise product. Following the windowed graph Fourier transform formulation in \cite{shuman2012windowed}, we define the localized node-frequency atom, 
$
    g_{j,\ell} = w_j\odot v_\ell,
$
and its normalized version, 
\begin{equation*}
\psi_{j,\ell} = \frac{w_j\odot v_\ell}{\|w_j\odot v_\ell\|_2}.
\end{equation*}
By construction, $\|\psi_{j,\ell}\|_2=1$, so the magnitude of the resulting localized graph Fourier coefficient is unaffected by the deterministic scaling of the localization window.

For the $a$th component of the $r$th copy $X^{(r)}$, we define the {\em localized graph Fourier coefficient} at node $j$ and graph frequency $\lambda_\ell$ as
$
Z_a^{(r)}(j,\ell) = \psi_{j,\ell}^\top X_a^{(r)},~ a=1,\ldots,p.
$
Collecting the $p$ componentwise coefficients gives
$Z^{(r)}(j,\ell)=\left(
Z_1^{(r)}(j,\ell),\ldots,
Z_p^{(r)}(j,\ell)
\right)^\top
\in\mathbb{R}^p.
$
We then define the single-realization local graph periodogram matrix by
\begin{equation*}
I_{\mc{G}}^{(r)}(j,\lambda_\ell)
=
Z^{(r)}(j,\ell)
Z^{(r)}(j,\ell)^\top.
\end{equation*}
To estimate the node-frequency spectral matrix $P(j,\lambda_\ell)$, we average these matrices over $R$ independent copies. The resulting estimator, which we call the {\em local graph periodogram}, is
\begin{equation*}
\hat P(j,\lambda_\ell):=\bar I_{\mc{G},R}(j,\lambda_\ell) = \frac{1}{R} \sum_{r=1}^{R} I_{\mc{G}}^{(r)}(j,\lambda_\ell).
\end{equation*}
Here, ``local'' refers to the localization around node $j$ induced by the window $w_j$. Both $I_{\mc{G}}^{(r)}(j,\lambda_\ell)$ and $\hat P(j,\lambda_\ell)$ are positive semidefinite by construction. We denote their common expectation by
\begin{equation*}
M_w(j, \lambda_\ell) = E\left[I_{\mc{G}}^{(r)}(j,\lambda_\ell)\right]= E\left[\hat P(j,\lambda_\ell)\right].
\end{equation*}

For a fixed graph and localization window, averaging across independent copies reduces sampling variability, but leaves the bias $M_w(j,\lambda_\ell)-P(j,\lambda_\ell)$
unchanged. In the following subsection, we examine the contributions of sampling error and bias to the estimation error on a fixed graph.

\subsection{Estimation Error on a Fixed Graph}
\label{sec:local-periodogram-approximation}
\label{sec:R-asymptotics}

To decompose the estimation error, we first identify two sources of bias. One is frequency leakage induced by node localization. The spectral energy of a graph Fourier mode $v_\ell$ is concentrated entirely at the graph frequency $\lambda_\ell$. Multiplying $v_\ell$ by the localization window $w_j$ localizes the mode around node $j$ but may spread its spectral energy across multiple graph frequencies. In particular, the normalized atom $\psi_{j,\ell}$ generally has nonzero coefficients at multiple graph frequencies when expanded in the graph Fourier basis, $\psi_{j,\ell} = \sum_{m=1}^{n} \gamma_j(\ell,m)v_m$ with $\gamma_j(\ell,m) = v_m^\top\psi_{j,\ell}$. We quantify this frequency leakage through the weights $K_j(\ell,m) = \left| \gamma_j(\ell,m) \right|^2$. Since $\{v_m\}_{m=1}^n$ forms an orthonormal basis, Parseval's identity gives
\begin{equation*}
\sum_{m=1}^{n}
K_j(\ell,m) = \sum_{m=1}^{n} \left| \gamma_j(\ell,m) \right|^2 =  \|\psi_{j,\ell}\|_2^2 = 1.
\end{equation*}
Thus, $K_j(\ell,\cdot)$ describes how the spectral energy of the normalized atom $\psi_{j,\ell}$ is distributed across graph frequencies. Using these weights, we define the weighted mixture of the spectral matrices at node $j$ across graph frequencies by 
\[
P_w^{\mathrm{mix}}(j,\lambda_\ell)
=\sum_{m=1}^n K_j(\ell,m)P(j,\lambda_m).
\] 
As shown in the proof of Proposition~\ref{prop:local-periodogram} in Appendix~\ref{app:prop-proof}, when the transfer matrices $D(j,\lambda)$ are identical across nodes, the expected local graph periodogram $M_w(j, \lambda_\ell)$ equals $P_w^{\mathrm{mix}}(j,\lambda_\ell)$. Even in this case, $P_w^{\mathrm{mix}}(j,\lambda_\ell)$ may differ from the target $P(j,\lambda_\ell)$, giving rise to frequency-leakage bias. Another source of bias arises from variation in the transfer matrices $D(j,\lambda)$ across nodes. Such variation can affect the expected local graph periodogram because the localized graph Fourier coefficient centered at node $j$ combines observations from multiple nodes.

For each fixed node $j$ and graph frequency $\lambda_\ell$,
the estimation error can be decomposed as
\begin{equation}
\label{eq:estimation-error}
\begin{aligned}
\hat P(j,\lambda_\ell)-P(j,\lambda_\ell)
&=\underbrace{\hat P(j,\lambda_\ell)-M_w(j,\lambda_\ell)}
_{\text{sampling error}}\\
&\quad+\underbrace{P_w^{\mathrm{mix}}(j,\lambda_\ell)-P(j,\lambda_\ell)}
_{B_{j\ell}^{\mathrm{freq}}}
+\underbrace{M_w(j,\lambda_\ell)-P_w^{\mathrm{mix}}(j,\lambda_\ell)}
_{B_{j\ell}^{\mathrm{node}}}.
\end{aligned}
\end{equation}
Here, $B_{j\ell}^{\mathrm{freq}}$ and $B_{j\ell}^{\mathrm{node}}$ denote the frequency-leakage bias and the node-variation bias, respectively.

We now consider the sampling error in (\ref{eq:estimation-error}). For each fixed node-frequency pair $(j,\lambda_\ell)$, the single-realization local graph periodogram matrices are independent and identically distributed (i.i.d.) across copies. By the law of large numbers, $\hat P(j,\lambda_\ell)\xrightarrow{\;p\;}M_w(j,\lambda_\ell)$ as $R\to\infty$. If the localized graph Fourier coefficients
have finite fourth moments, then each entry of
$I_{\mc{G}}^{(r)}(j,\lambda_\ell)$ has finite variance.
For fixed $p$, independence across copies gives
\[
E\|\hat P(j,\lambda_\ell)-M_w(j,\lambda_\ell)\|_F^2
=\frac{1}{R}E\|I_{\mc{G}}^{(1)}(j,\lambda_\ell)
-M_w(j,\lambda_\ell)\|_F^2
=O(R^{-1}).
\]
By Markov's inequality,
\begin{equation}
\label{eq:local-periodogram-rate}
\|\hat P(j,\lambda_\ell)-M_w(j,\lambda_\ell)\|_F
=O_P(R^{-1/2}).
\end{equation}
Thus, on a fixed graph, $\hat P(j,\lambda_\ell)$ is consistent for $M_w(j,\lambda_\ell)$ but not generally for $P(j,\lambda_\ell)$.

From (\ref{eq:estimation-error}), the bias decomposes as
\begin{equation}
\label{eq:decomposition}
M_w(j,\lambda_\ell)-P(j,\lambda_\ell)
=B_{j\ell}^{\mathrm{freq}}+B_{j\ell}^{\mathrm{node}}.
\end{equation}
To bound the frequency-leakage bias $B_{j\ell}^{\mathrm{freq}}$, we consider both the
spectral spread induced by the localization window and the variation of the spectral matrix across graph frequencies. We quantify the window-induced spectral spread around the target frequency $\lambda_\ell$ by
\begin{equation}
\label{eq:spectral-spread}
\Delta_{j\ell}^{\mathrm{freq}}
=\sum_{m=1}^n K_j(\ell,m)|\lambda_\ell-\lambda_m|.
\end{equation}
To measure how rapidly the node-frequency spectral matrix varies with graph frequency, we define
\begin{equation}
\label{eq:spectral-variation}
\mc{L}_P =
\max_{j=1,\ldots,n}
\max_{\substack{m,\ell\\ \lambda_m\neq\lambda_\ell}}
\frac{\|P(j,\lambda_m)-P(j,\lambda_\ell)\|_F}
{|\lambda_m-\lambda_\ell|}.
\end{equation}
In the fixed-graph setting considered here, $\mc{L}_P$ is finite and quantifies the maximum rate of spectral variation. As shown in \Cref{prop:local-periodogram} below, the product $\mc{L}_P\Delta_{j\ell}^{\mathrm{freq}}$ provides an upper bound on the norm of the frequency-leakage bias. To bound the node-variation bias $B_{j\ell}^{\mathrm{node}}$, we use the graph-smoothness condition of (\ref{eq:node-smoothness}). 
\begin{proposition}[Finite-graph bias bound]
\label{prop:local-periodogram}
For each fixed node $j$ and graph frequency $\lambda_\ell$,
the frequency-leakage bias satisfies
\[
\|B_{j\ell}^{\mathrm{freq}}\|_F
\le \mc{L}_P\Delta_{j\ell}^{\mathrm{freq}}.
\]
If the graph $\mc{G}$ is connected and the graph-smoothness
condition (\ref{eq:node-smoothness}) holds, then the node-variation bias satisfies
\begin{equation*}
\|B_{j\ell}^{\mathrm{node}}\|_F
\le 2\sqrt{\|P_w^{\mathrm{mix}}(j,\lambda_\ell)\|_{\mathrm{op}}}
\,r_{j\ell}+r_{j\ell}^2
\le C_{1,j\ell}\sqrt{\delta}+C_{2,j\ell}\delta.
\end{equation*}
Consequently,
\begin{align*}
\|M_w(j,\lambda_\ell)-P(j,\lambda_\ell)\|_F
&\le \mc{L}_P\Delta_{j\ell}^{\mathrm{freq}}
+2\sqrt{\|P_w^{\mathrm{mix}}(j,\lambda_\ell)\|_{\mathrm{op}}}
\,r_{j\ell}+r_{j\ell}^2\\
&\le \mc{L}_P\Delta_{j\ell}^{\mathrm{freq}}
+C_{1,j\ell}\sqrt{\delta}+C_{2,j\ell}\delta.
\end{align*}
Here, $\|\cdot\|_{\mathrm{op}}$ denotes the operator norm. The finite nonnegative quantities $r_{j\ell}$, $C_{1,j\ell}$, and $C_{2,j\ell}$ are explicitly defined in Appendix~\ref{app:prop-proof}.
\end{proposition}
\Cref{prop:local-periodogram} provides a finite-graph bound on the bias of the local graph periodogram. The term $\mc{L}_P\Delta_{j\ell}^{\mathrm{freq}}$ captures the joint effect of spectral variation (measured by $\mc{L}_P$) and window-induced spectral spread (measured by $\Delta_{j\ell}^{\mathrm{freq}}$). Here, $\mc{L}_P$ is determined by the specified node-varying filter representation, whereas $\Delta_{j\ell}^{\mathrm{freq}}$ depends on the graph and the chosen localization window. The remaining terms, $C_{1,j\ell}\sqrt{\delta}+C_{2,j\ell}\delta$, bound the node-variation bias in terms of the local-stationarity parameter $\delta$.

Combining (\ref{eq:estimation-error}) with \Cref{prop:local-periodogram}, we obtain
\[
\begin{aligned}
\|\hat P(j,\lambda_\ell)-P(j,\lambda_\ell)\|_F
&\le \|\hat P(j,\lambda_\ell)-M_w(j,\lambda_\ell)\|_F +\mc{L}_P\Delta_{j\ell}^{\mathrm{freq}}
+C_{1,j\ell}\sqrt{\delta}+C_{2,j\ell}\delta.
\end{aligned}
\]
The first term on the right-hand side is $O_P(R^{-1/2})$ by (\ref{eq:local-periodogram-rate}), whereas the remaining terms bound the norm of the bias. For a fixed graph and localization window, this bias does not generally vanish as $R\to\infty$.

Both components of the bias depend on the choice of the localization window. A narrower window may reduce the contribution of nodes whose transfer matrices differ from those at node $j$, but it may also increase frequency leakage. This trade-off motivates the use of a window with adjustable width.

\subsection{Heat-Kernel Localization Window}
\label{sec:window-choice}

The preceding estimation framework is valid for a general node-localization window $w_j$. In this paper, we use a heat-kernel window centered at node $j$, defined by
\begin{equation}
\label{eq:heat-kernel-window}
w_j^{(s)} = \exp(-sL)e_j, \qquad s>0,
\end{equation}
where $e_j$ is the basis graph signal taking the value one at node $j$ and zero elsewhere. The matrix $\exp(-sL)$ is the graph heat-diffusion operator \citep{thanou2017learning}, so $w_j^{(s)}$ can be interpreted as the result of diffusing a unit mass initially placed at node $j$ over the graph for diffusion time $s$.

The diffusion time $s$ controls the window width. For small $s$, $w_j^{(s)}$ is highly concentrated around node $j$, whereas larger $s$ spreads the window over a broader neighborhood in the graph. In particular, $w_j^{(s)}\to e_j$ as $s\to0$, while on a connected graph $w_j^{(s)}\to n^{-1}\mathbf 1$ as $s\to\infty$. The corresponding normalized node-frequency atom is
\begin{equation*}
    \psi_{j,\ell}^{(s)}
=
\frac{
w_j^{(s)}\odot v_\ell
}{
\|w_j^{(s)}\odot v_\ell\|_2
}.
\end{equation*}
In numerical applications, we quantify the extent of node localization using the effective number of nodes covered by the window, defined as
\begin{equation*}
    N_{\mathrm{eff}, j}(s) = \frac{1}{\sum_{j'=1}^n \theta_{jj'}(s)^2},
\end{equation*}
where 
\begin{equation*}
    \theta_{jj'}(s) = \frac{w_{j}^{(s)}(j')^2}{\sum_{i=1}^{n} w_{j}^{(s)}(i)^2}
\end{equation*}
is the proportion of the window's total energy at node $j'$. If all energy is concentrated at node $j$, then $N_{\mathrm{eff}, j}(s)=1$. If the energy is distributed equally among exactly $m$ nodes and is zero elsewhere, then $N_{\mathrm{eff}, j}(s) = m$.  For the analyses in Sections~\ref{sec:num_exp} and \ref{sec:pca}, we choose $s$ so that the median of $N_{\mathrm{eff},j}(s)$ across nodes equals a prescribed target value.

In the following two subsections, we allow $s$ to vary with the graph size $n$. We first establish sufficient conditions under which the bias vanishes as $n\to\infty$. We then derive consistency and convergence rates for the proposed estimator as both the graph size and the number of independent realizations increase.

\subsection{Bias Convergence and Asymptotic Uniqueness on Growing Graphs}
\label{sec:growing-graph-bias}

The quantities $\mc{L}_P$, $C_{1,j\ell}$, and $C_{2,j\ell}$ in \Cref{prop:local-periodogram} may vary with the graph size $n$. We therefore return to the decomposition in (\ref{eq:decomposition}) and derive bounds on the two bias components to establish sufficient conditions under which the bias vanishes uniformly over a specified set of node-frequency pairs as $n\to\infty$.

Consider a deterministic sequence of connected, undirected, weighted graphs and their corresponding node-varying filter models as $n$ tends to infinity. Each graph has nonnegative edge weights and no self-loops. For each $n$, select a nonempty set of nodes $\mathcal J_n\subseteq\{1,\ldots,n\}$ and a nonempty set of frequency indices $\mathcal I_n\subseteq\{1,\ldots,n\}$, and write $\mathcal S_n=\mathcal J_n\times\mathcal I_n$ for the resulting set of node-frequency pairs. Throughout the analysis of growing graphs and the corresponding proofs, we suppress dependence on $n$ in the graph, its eigensystem, the filter coefficients, and the associated spectral quantities, while retaining all node and frequency indices. Thus, for $(j,\ell)\in\mathcal S_n$, $\psi_{j,\ell}$, $P(j,\lambda_\ell)$, and $M_w(j,\lambda_\ell)$ denote the quantities for the graph of size $n$ at that pair. All limits below are taken as $n\to\infty$; no identification of nodes or modes across graphs is required. A single selected sequence of pairs corresponds to $|\mathcal S_n|=1$.

We restrict the model to a fixed polynomial degree $K$ independent of $n$ by setting the coefficients of higher powers of $L$ to zero. The number of variables $p$ is also fixed. Let
$
C_k(q)=\bigl(c_{k,ab}^{(q)}\bigr)_{a,b=1}^p
$ and 
$D(q,\lambda)=\sum_{k=0}^{K}C_k(q)\lambda^k$ for $n>K$.
For each $n$, we use the heat-kernel window $w_j=w_j^{(s_n)}$ defined in (\ref{eq:heat-kernel-window}). The diffusion time $s_n>0$ may depend on $n$ and is the same for all pairs in $\mathcal S_n$. Since the window is strictly positive on a connected graph, the normalized atom $\psi_{j,\ell}$ is well defined.

Assume the following conditions, with constants independent of $n$.
\begin{enumerate}[label=(A\arabic*),ref=A\arabic*,leftmargin=3.5em]
\item\label{ass:gg-stability}
There exist $0<\lambda_\ast<\infty$ and $0\le M_1<\infty$ such that, for all $n$,
\begin{equation*}
\lambda_n\le\lambda_\ast,
\qquad
\max_{0\le k\le K}\max_{1\le q\le n}\|C_k(q)\|_F\le M_1.
\end{equation*}
\item\label{ass:gg-window-energy}
There exists $0\le M_2<\infty$ such that, for all $n$ and all $j\in\mathcal J_n$,
\begin{equation}
\label{eq:gg-window-energy}
\frac{w_j^\top Lw_j}{\|w_j\|_2^2}\le\frac{M_2}{s_n}.
\end{equation}
\item\label{ass:gg-coefficient-variation}
There exist a positive sequence $\nu_n\to\infty$ and $0\le M_3<\infty$ such that, for all $n$ and all $j\in\mathcal J_n$,
\begin{equation*}
\max_{0\le k\le K}
\frac{\sum_{q=1}^{n}w_j(q)^2\|C_k(q)-C_k(j)\|_F^2}
{\|w_j\|_2^2}
\le M_3\frac{s_n}{\nu_n^2}.
\end{equation*}
\end{enumerate}
Condition (\ref{ass:gg-stability}) controls the frequency range and filter magnitude. Condition (\ref{ass:gg-window-energy}) controls the variation of the heat window across the graph, while (\ref{ass:gg-coefficient-variation}) controls the weighted variation of the filter coefficients relative to those at node $j$.
Conditions (\ref{ass:gg-window-energy}) and (\ref{ass:gg-coefficient-variation}) do not depend on the frequency index $\ell$, and the same constants $M_2$ and $M_3$ apply to every $j\in\mathcal J_n$. Condition (\ref{ass:gg-coefficient-variation}) is a local, window-weighted counterpart of the global smoothness condition (\ref{eq:node-smoothness}). The growing-graph results do not require the global condition.

To derive the bias bound below, we define
\begin{equation}
\label{eq:gg-kappa}
\kappa_{j\ell}
=\frac{\|v_\ell\|_\infty^2\|w_j\|_2^2}
{\|w_j\odot v_\ell\|_2^2},
\end{equation}
where $\|v_\ell \|_\infty=\max_{1\le q\le n}|v_\ell(q)|$. Since $\|w_j\odot v_\ell\|_2^2\le\|v_\ell\|_\infty^2\|w_j\|_2^2$, we have $\kappa_{j\ell}\ge1$. This quantity is large when $|v_\ell(q)|$ is small relative to $\|v_\ell\|_\infty$ at nodes where $w_j(q)$ is large, for example, when the mode is localized away from node $j$. We also define its maximum over the node-frequency pairs in $\mathcal S_n$ by
\[
\bar\kappa_n=\max_{(j,\ell)\in\mathcal S_n}\kappa_{j\ell}.
\]

\begin{theorem}[Bias convergence on growing graphs]
\label{prop:growing-graph-bias}
Under conditions (\ref{ass:gg-stability})--(\ref{ass:gg-coefficient-variation}), there exists a constant $C<\infty$, independent of $n$ and of the pair, such that, for every $(j,\ell)\in\mathcal S_n$,
\begin{equation}
\label{eq:gg-bias-bound}
\|M_w(j,\lambda_\ell)-P(j,\lambda_\ell)\|_F
\le C\left\{
\frac{\kappa_{j\ell}}{s_n}
+\frac{\sqrt{\kappa_{j\ell}s_n}}{\nu_n}
+\frac{\kappa_{j\ell}s_n}{\nu_n^2}
\right\}.
\end{equation}
Consequently, if
\begin{equation}
\label{eq:gg-scale-conditions}
\frac{\bar\kappa_n}{s_n}\longrightarrow0,
\qquad
\frac{\bar\kappa_n s_n}{\nu_n^2}\longrightarrow0
\qquad\text{as }\; n\to\infty,
\end{equation}
then
\[
\sup_{(j,\ell)\in\mathcal S_n}\|M_w(j,\lambda_\ell)-P(j,\lambda_\ell)\|_F\longrightarrow0,
\qquad\text{as }\; n\to\infty.
\]
\end{theorem}

The first term in (\ref{eq:gg-bias-bound}) bounds the norm of the frequency-leakage component $B_{j\ell}^{\mathrm{freq}}$, while the remaining terms bound the norm of the node-variation component $B_{j\ell}^{\mathrm{node}}$ in the decomposition (\ref{eq:decomposition}). The order $\kappa_{j\ell}/s_n$ in the first term follows from a Taylor expansion of $P(j,\lambda)$ that accounts for cancellation between positive and negative frequency differences. The two conditions in (\ref{eq:gg-scale-conditions}) reflect the trade-off discussed in \Cref{sec:local-periodogram-approximation}. The first condition, $\bar\kappa_n/s_n\to0$, ensures that the window-induced frequency spread vanishes, so the frequency-leakage bias tends to zero as $n\to\infty$. The second condition, $\bar\kappa_n s_n/\nu_n^2\to0$, ensures that coefficient variation within the window becomes negligible, so the node-variation bias also tends to zero as $n\to\infty$. When $\bar\kappa_n$ is bounded, (\ref{eq:gg-scale-conditions}) reduces to $\sqrt{s_n}\to\infty$ and $\sqrt{s_n}/\nu_n\to0$. These conditions are analogous to the requirements $N\to\infty$ and $N/T\to0$ in locally stationary time series, where $N$ denotes the local segment length and $T$ denotes the total length of the time series  \citep{dahlhaus1997fitting}. The theorem allows $\bar\kappa_n$ to increase with $n$ provided the two rate conditions hold. These conditions are sufficient for bias convergence. Increasing the number of nodes alone does not guarantee it. A proof appears in Appendix~\ref{app:growing-graph-proof}.

\begin{remark} [Role of $\mathcal S_n$]
The set $\mathcal S_n$ specifies the node-frequency pairs over which the assumptions and convergence conditions hold uniformly. It may include all node-frequency pairs when these conditions hold over the entire graph and frequency range. Otherwise, the conclusion applies to a subset on which the required bounds hold uniformly; for instance, pairs where $v_\ell$ is nearly zero over the window, and thus $\kappa_{j\ell}$ is large, may need to be excluded.
\end{remark}

The bias convergence established in \Cref{prop:growing-graph-bias} also has an important implication for the uniqueness of the node-frequency spectral matrix. Recall that in \Cref{sec:node-freq-spectral}, we defined $P(j,\lambda_\ell)$ through a specified node-varying filter representation. A natural question is whether different filter representations with the same covariance structure yield the same node-frequency spectral matrix. Let $\operatorname{vec}(X)=(X_1^\top,\ldots,X_p^\top)^\top \in\mathbb R^{np}$ denote the vector obtained by stacking the columns of $X$. For a given graph and choice of localization windows, $M_w(j,\lambda_\ell)$ depends on the process only through the $np\times np$ covariance matrix of $\operatorname{vec}(X)$. Consequently, two filter representations with the same covariance structure yield the same $M_w(j,\lambda_\ell)$. Applying \Cref{prop:growing-graph-bias} to both representations then gives the following result.

\begin{corollary}[Asymptotic uniqueness of the spectral matrix]
\label{cor:gg-uniqueness}
Suppose two filter representations on the same graph sequence yield the same covariance matrix of $\operatorname{vec}(X)$ for each $n$. If both representations satisfy (\ref{ass:gg-stability})--(\ref{ass:gg-coefficient-variation}) and (\ref{eq:gg-scale-conditions}) for the same windows and sets $\mathcal S_n$, their spectral matrices $P$ and $P'$ satisfy
\[
\sup_{(j,\ell)\in\mathcal S_n}
\|P(j,\lambda_\ell)-P'(j,\lambda_\ell)\|_F\longrightarrow0, \qquad\text{as }\; n\to\infty.
\]
\end{corollary}

Thus, within this class of representations, the covariance
structure of $X$ asymptotically determines the node-frequency
spectral matrix on $\mathcal S_n$. This result does not imply uniqueness of the spectral matrix on a fixed graph or uniqueness of the underlying filters.

\subsection{Consistency and Convergence Rates}
\label{sec:gg-rates}
We now turn to the consistency and convergence rates of the proposed estimator as both the graph size $n$ and the number of independent realizations $R_n$ increase. 
In \Cref{prop:growing-graph-bias}, we established
sufficient conditions for the bias to vanish uniformly
over $\mathcal S_n$. It remains to control the sampling
error $\hat P(j,\lambda_\ell)-M_w(j,\lambda_\ell)$. The fourth moments used to derive the fixed-graph rate in (\ref{eq:local-periodogram-rate}) may vary with $n$ and $(j,\ell)$. To control the mean squared sampling error over $\mathcal S_n$, we impose the following uniform fourth-moment bound.
\begin{enumerate}[label=(A\arabic*),ref=A\arabic*,leftmargin=3.5em,start=4]
\item\label{ass:gg-fourth}
There exists $0\le M_4<\infty$ such that, for all $n$
and all $(j,\ell)\in\mathcal S_n$,
\begin{equation*}
E\|Z^{(1)}(j,\ell)\|_2^4\le M_4.
\end{equation*}
\end{enumerate}
A sufficient condition for (\ref{ass:gg-fourth}) in terms of the white-noise inputs is provided in Appendix~\ref{app:growing-graph-proof}. 

\begin{theorem}[Consistency and convergence rates]
\label{thm:gg-consistency}
Suppose (\ref{ass:gg-stability})--(\ref{ass:gg-coefficient-variation}) and (\ref{eq:gg-scale-conditions}) hold and $R_n\to\infty$ as $n\to\infty$.
\begin{enumerate}[label=(\alph*),ref=(\alph*),font=\normalfont,leftmargin=*]
\item\label{part:gg-mse} \textup{Mean-square consistency.}
If (\ref{ass:gg-fourth}) also holds, then
\[
\sup_{(j,\ell)\in\mathcal S_n}E\|\hat P(j,\lambda_\ell)-P(j,\lambda_\ell)\|_F^2
=O\!\left(\frac{1}{R_n}+\frac{\bar\kappa_n^2}{s_n^2}
+\frac{\bar\kappa_n s_n}{\nu_n^2}\right)\longrightarrow0.
\]
In particular, for any deterministic sequence $(j_n,\ell_n)\in\mathcal S_n$,
\[
\|\hat P(j_n,\lambda_{\ell_n})-P(j_n,\lambda_{\ell_n})\|_F
=O_P\!\left(R_n^{-1/2}+\frac{\bar\kappa_n}{s_n}
+\frac{\sqrt{\bar\kappa_n s_n}}{\nu_n}\right).
\]

\item\label{part:gg-uniform} \textup{Uniform consistency under Gaussian inputs.}
For each of the $R_n$ independent realizations, let $\epsilon_1,\ldots,\epsilon_p$ be independent $N_n(0,\mathrm{I}_n)$ inputs. Then,  (\ref{ass:gg-fourth}) holds automatically. If $\log(2|\mathcal S_n|)=o(R_n)$, then
\[
\sup_{(j,\ell)\in\mathcal S_n}\|\hat P(j,\lambda_\ell)-P(j,\lambda_\ell)\|_F
=O_P\!\left(\sqrt{\frac{\log(2|\mathcal S_n|)}{R_n}}
+\frac{\bar\kappa_n}{s_n}+\frac{\sqrt{\bar\kappa_n s_n}}{\nu_n}\right)
=o_P(1).
\]
\end{enumerate}
\end{theorem}

Part~\ref{part:gg-mse} of \Cref{thm:gg-consistency} bounds the largest mean squared error over $\mathcal S_n$. Under the conditions of part~\ref{part:gg-uniform}, the maximum estimation error over $\mathcal S_n$ converges to zero in probability. The additional factor $\sqrt{\log(2|\mathcal S_n|)}$ in the sampling error bound arises from controlling the errors at all selected node-frequency pairs simultaneously. The following example verifies the conditions of \Cref{prop:growing-graph-bias} for a sequence of path graphs and shows how \Cref{thm:gg-consistency}\ref{part:gg-mse} yields an explicit convergence rate in terms of $n$ and $R_n$.

\begin{example}[Spectral estimation on growing path graphs]
\label{ex:gg-path}
Consider a unit-weight path graph with $n$ nodes and
let $x_j=(j-1)/(n-1)$ denote the normalized position
of node $j$. Here, the graph frequencies are given by $\lambda_\ell=2-2\cos((\ell-1)\pi/n)$. For fixed Lipschitz functions $F_k:[0,1]\to\mathbb R^{p\times p}$, set $C_k(j)=F_k(x_j)$. For $(x,\lambda)\in[0,1]\times[0,4]$, define
\[
D_\infty(x,\lambda)=\sum_{k=0}^K F_k(x)\lambda^k,
\qquad
P_\infty(x,\lambda)
=D_\infty(x,\lambda)D_\infty(x,\lambda)^\top.
\]
By construction, $D(j,\lambda_\ell) =D_\infty(x_j,\lambda_\ell)$ and hence
$P(j,\lambda_\ell)=P_\infty(x_j,\lambda_\ell)$ for every node-frequency pair. To ensure that $\kappa_{j\ell}$ remains uniformly bounded across all nodes and selected frequencies, we consider the constant mode and a band of interior graph frequencies. Specifically, we set $\mathcal J_n=\{1,\ldots,n\}$ and $\mathcal I_n=\{1\}\cup \{\ell\in\{2,\ldots,n\}:\theta_0\le(\ell-1)\pi/n\le\pi-\theta_0\}$ for some fixed $0<\theta_0<\pi/2$. We choose $s_n\asymp n^{2/3}$. As verified in Appendix~\ref{app:growing-graph-proof}, conditions (\ref{ass:gg-stability})--(\ref{ass:gg-coefficient-variation}) hold with $\nu_n=n$, and $\bar\kappa_n=O(1)$. With this choice of $s_n$, the two leading terms in the bias bound (\ref{eq:gg-bias-bound}) are both of order $n^{-2/3}$. Under (\ref{ass:gg-fourth}) and $R_n\to\infty$, \Cref{thm:gg-consistency}\ref{part:gg-mse} yields, for any deterministic sequence $(j_n,\ell_n)\in\mathcal S_n$,
\[
\|\hat P(j_n,\lambda_{\ell_n})
-P_\infty(x_{j_n},\lambda_{\ell_n})\|_F
=O_P(R_n^{-1/2}+n^{-2/3}).
\]
The Lipschitz continuity of the coefficient functions $F_k$ ensures the joint continuity of $P_\infty$ in $(x,\lambda)$. Consequently, if $x_{j_n}\to x$ and $\lambda_{\ell_n}\to\lambda$, then
\[
\hat P(j_n,\lambda_{\ell_n})
\xrightarrow{\;p\;}P_\infty(x,\lambda).
\]
Thus, on a growing path graph, the proposed estimator is consistent for a fixed spectral matrix at the limiting node position and graph frequency. As $n\to\infty$, the grid points $(x_j,\lambda_\ell)$ for the selected interior modes become dense in $[0,1]\times[2-2\cos\theta_0,2+2\cos\theta_0]$. By \Cref{cor:gg-uniqueness} and continuity, any two representations in this example with the same covariance matrix of $\operatorname{vec}(X)$ for each $n$ therefore yield the same $P_\infty$ on this rectangle. Since each entry of $P_\infty(x,\lambda)$ is a polynomial in $\lambda$ for fixed $x$, this identification extends to the entire frequency range $[0,4]$.
\end{example}

\section{Numerical Experiments} \label{sec:num_exp}
\subsection{Simulation Study} \label{sec:simul}
We evaluate the recovery of node-dependent power and cross-spectral structure using the proposed estimator, compare its performance with global graph spectral estimation, and examine the effects of the choice of localization window. We consider two underlying graphs: a weighted path graph and a weighted irregular geometric graph, each with $n=50$ nodes. For each graph, we run $B=200$ independent Monte Carlo trials, each generating $R=400$ independent copies of a $p$-variate graph process with $p=8$. Specifically, following (\ref{eq:locally-stationary-multivariate-graph-filter}), the $r$th copy in trial $b$ is generated by
\begin{equation*}
X_a^{(b,r)} = 
\sum_{c=1}^{p}
\mr{H}_{ac}^{\mathrm{nv}}\epsilon_c^{(b,r)},
\qquad
a=1,\ldots,p,
\end{equation*}
where $b=1,\ldots,B$, $r=1,\ldots,R$, and $\epsilon_c^{(b,r)}\sim N_n(0,\mathrm{I}_n)$ independently across $c$, $b$, and $r$. The graph and filter coefficients are held fixed across trials and copies within each setting.

\begin{figure}[!t]
    \centering
    \includegraphics[width=0.95\linewidth]{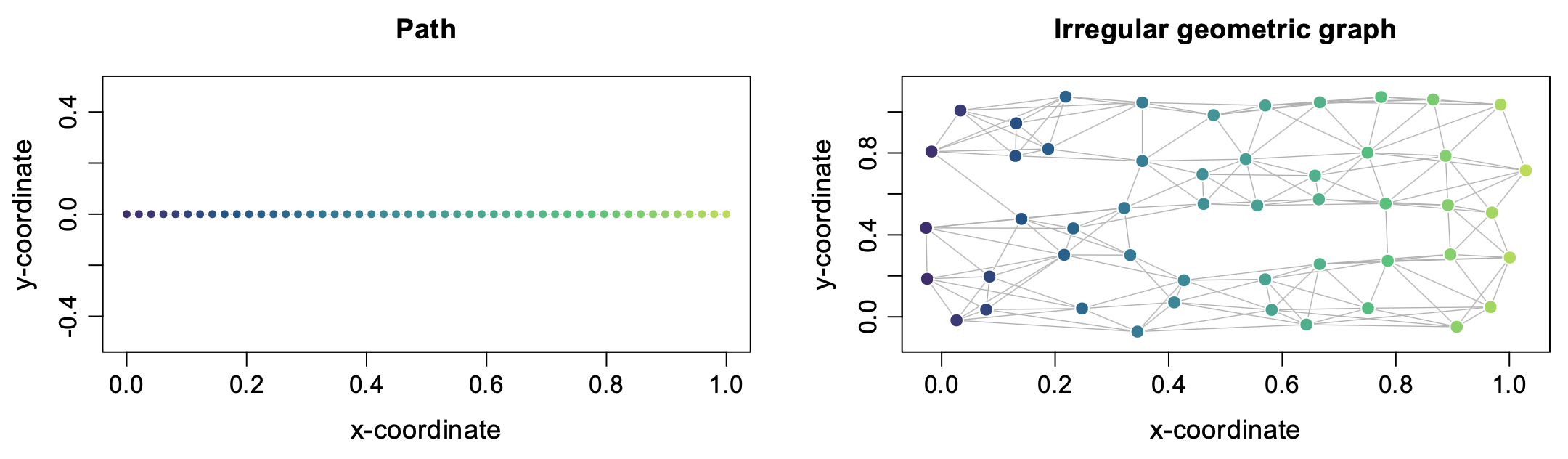}
    \vspace{-3mm}
    \caption{Simulation graphs with 50 nodes, a path graph (left) and an irregular graph (right). Colors indicate horizontal position.}
    \label{fig:path_irregular}
\end{figure}

For the path graph, we connect consecutive nodes at coordinates $((j-1)/49,0)$, $j=1,\ldots,50$, with edge weights independently drawn from $\operatorname{Unif}(0.8,1.2)$. For the irregular graph, we perturb an equally spaced $10\times5$ rectangular grid on $[0,1]^2$. We connect the resulting points using symmetrized 6-nearest neighbors and assign weights $a_{ij}=\exp(-d_{ij}^2/d_M^2)$, where $d_{ij}$ is the Euclidean distance between nodes $i$ and $j$, and $d_M$ is the median distance over connected pairs. Both graphs and their weights are held fixed across Monte Carlo trials and are displayed in \Cref{fig:path_irregular}.

We construct a family of graph processes ranging from stationary to node-dependent processes with power and cross-spectral structures. To this end, we partition the eight variables into two groups and specify node-varying filters that produce distinct spatial patterns of spectral variation at low and high graph frequencies. This setup allows us to assess whether the proposed local graph periodogram recovers power and cross-spectral structures as node dependence increases.

To generate the graph process in (\ref{eq:locally-stationary-multivariate-graph-filter}), we use node-varying polynomial filters of degree one, 
$
 \mr{H}_{ab}^{\mathrm{nv}} = \operatorname{diag} \bigl(c_{0,ab}^{(1)},\ldots,c_{0,ab}^{(n)}\bigr) +  \operatorname{diag} \bigl(c_{1,ab}^{(1)},\ldots,c_{1,ab}^{(n)}\bigr)L   
$.
Write $C_k(j)=\bigl(c_{k,ab}^{(j)}\bigr)_{a,b=1}^p$ for $k=0,1$, which collects the coefficients at node $j$ for all pairs of variables. We choose these coefficients to produce power and cross-spectral structures that vary across both nodes and graph frequencies. 
We first specify the node dependence. Let $\alpha=(1,1,1,1,0,0,0,0)^\top/2$ and $\beta=(0,0,0,0,1,1,1,1)^\top/2$ be unit vectors representing equal contributions from the first and second groups of four variables, respectively. Let $x_j$ denote the horizontal coordinate of node $j$, and define the normalized horizontal position as $t_j=(x_j-\min_q x_q)/(\max_q x_q-\min_q x_q)$. We define two orthonormal directions that vary with horizontal position, $\alpha_j=\cos(\eta \pi t_j/2)\,\alpha+\sin(\eta\pi t_j/2)\,\beta$ and $\beta_j=-\sin(\eta\pi t_j/2)\,\alpha+\cos(\eta\pi t_j/2)\,\beta$, where $\eta$ controls the extent of their rotation across nodes.

We next introduce frequency dependence by setting
\begin{equation*}
C_0(j)=\tfrac12 \mathrm{I}_p+\tfrac52 \alpha_j \alpha_j^\top+\tfrac12 \beta_j \beta_j^\top,
\qquad C_1(j)=\frac{2}{\lambda_n}(\beta_j \beta_j^\top-\alpha_j \alpha_j^\top).
\end{equation*}
The corresponding node-dependent transfer matrix is $D(j,\lambda)=C_0(j)+\lambda C_1(j)$. Since $\alpha_j$ and $\beta_j$ are orthonormal, the node-frequency spectral matrix $P(j,\lambda)=D(j,\lambda)D(j,\lambda)^\top$ can be written as
\begin{equation*}
  P(j,\lambda)
=
\frac14 \mathrm{I}_p
+
\left\{\left(3-\frac{2\lambda}{\lambda_n}\right)^2-\frac14\right\}
\alpha_j\alpha_j^\top
+
\left\{\left(1+\frac{2\lambda}{\lambda_n}\right)^2-\frac14\right\}
\beta_j\beta_j^\top.  
\end{equation*}
The frequency-dependent coefficients determine the relative contributions of the two matrices, $\alpha_j\alpha_j^\top$ and $\beta_j\beta_j^\top$, whose entries vary across nodes when $\eta>0$. Together, these terms yield node-dependent power and cross-spectral densities, which correspond to the diagonal and off-diagonal entries of $P(j,\lambda)$, respectively. At $\lambda=\lambda_n/2$, the two coefficients coincide, and the node dependence disappears under this construction.

We consider $\eta=0, 0.5, 1$. Setting $\eta=0$ yields a stationary case with filter coefficients constant across nodes. The choices $\eta=0.5$ and $\eta=1$ introduce node dependence through the rotation of $\alpha_j$ and $\beta_j$. In particular, when $\eta=1$, $\alpha_j$ transitions from $\alpha$ to $\beta$ as $t_j$ increases from zero to one, while $\beta_j$ changes from $\beta$ to $-\alpha$. Consequently, the first group exhibits higher power spectral densities near the left side of the graph at low graph frequencies and near the right side at high graph frequencies. The second group exhibits the opposite spatial pattern. The construction also induces cross-spectra between the two groups that vary across nodes and graph frequencies.

Within each graph and trial, the same white-noise inputs are used across values of $\eta$, and all window choices are evaluated on the same generated data. The localization windows are calibrated so that the median $N_{\mathrm{eff},j}(s)$ equals 4, 8, or 12. We compare the proposed local graph periodogram $\hat{P}(j,\lambda_\ell)$ with the global graph periodogram defined in (\ref{eq:stationary_estimator}), which assigns the same estimated spectral matrix to all nodes at each graph frequency.

\begin{figure}[!t]
    \centering
    \includegraphics[width=0.87\linewidth]{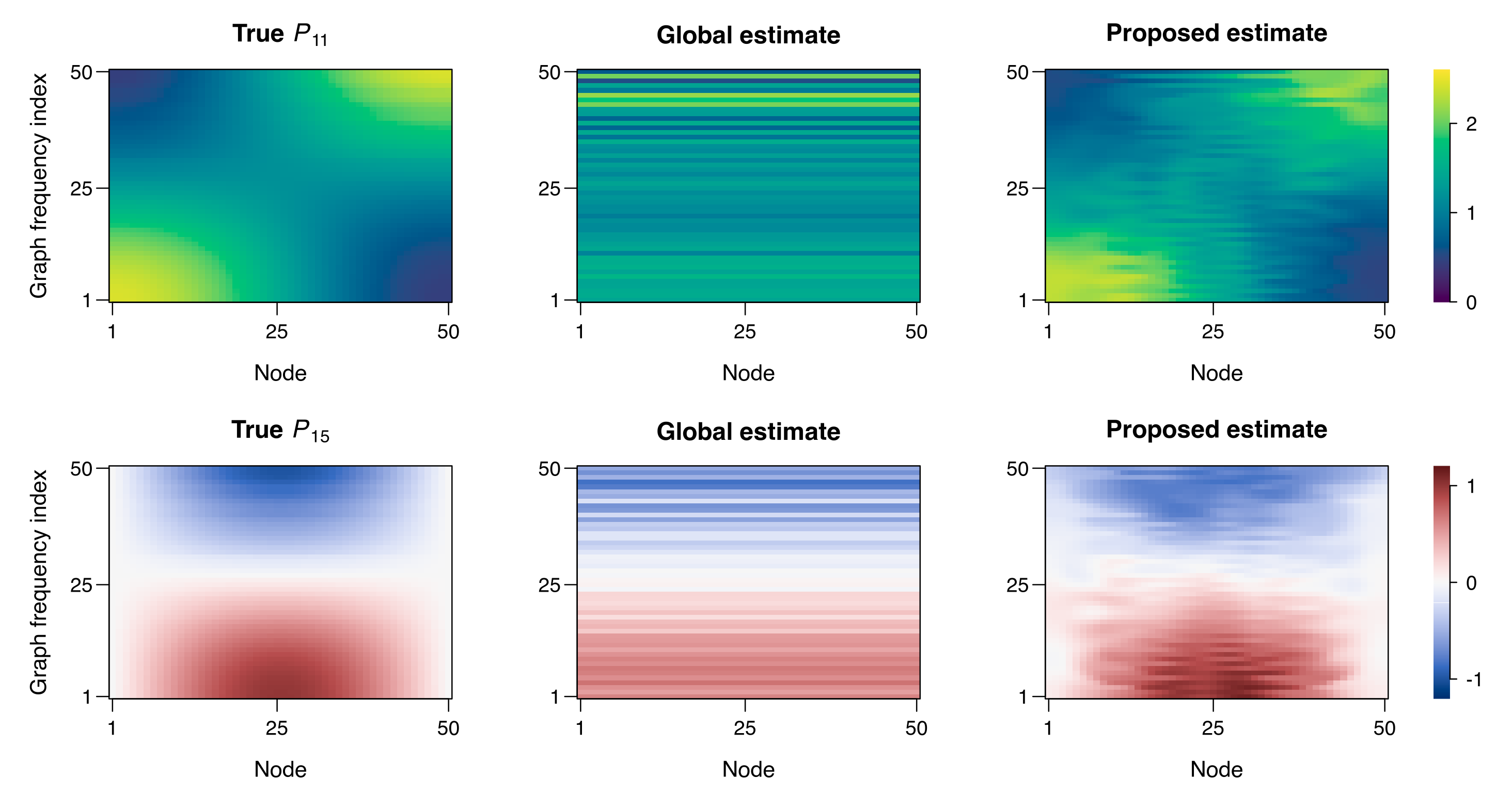}
    \vspace{-3mm}
    \caption{Spectral recovery on the path graph for $\eta=1$. Columns show the true spectra (left), estimates from the global graph periodogram (middle), and estimates from the proposed local graph periodogram (right). Rows correspond to $P_{11}(j,\lambda_\ell)$ (top) and $P_{15}(j,\lambda_\ell)$ (bottom).}
    \label{fig:spectral_recovery_path}
\end{figure}

\begin{figure}[!t]
    \centering
    \includegraphics[width=0.87\linewidth]{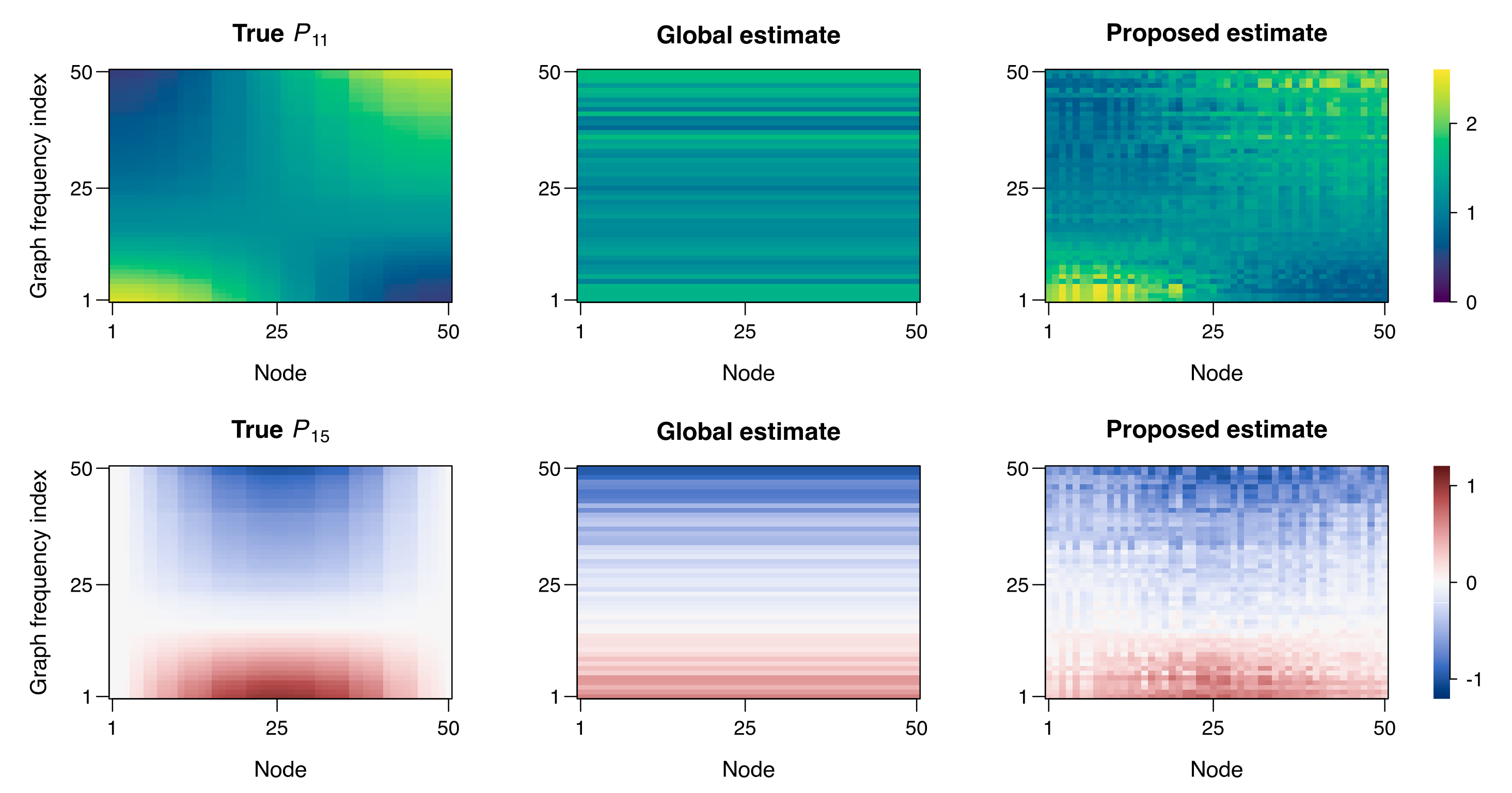}
     \vspace{-3mm}
    \caption{Spectral recovery on the irregular graph for $\eta=1$. Columns show the true spectra (left), estimates from the global graph periodogram (middle), and estimates from the proposed local graph periodogram (right). Rows correspond to $P_{11}(j,\lambda_\ell)$ (top) and $P_{15}(j,\lambda_\ell)$ (bottom).}
    \label{fig:spectral_recovery_irregular}
\end{figure}

Figures~\ref{fig:spectral_recovery_path} and \ref{fig:spectral_recovery_irregular} compare the true and estimated spectra for $\eta=1$ on the path and irregular graphs, respectively. The top rows show the node-frequency power spectral density of variable 1, $P_{11}(j,\lambda_\ell)$, while the bottom rows show the node-frequency cross-spectral density between variables 1 and 5, $P_{15}(j,\lambda_\ell)$. Under this construction, all variables in the first group have the same power spectrum, and all pairs consisting of one variable from each group have the same cross-spectrum. Thus, $P_{11}$ and $P_{15}$ are representative entries. The first columns show the true spectra, while the second and third columns show estimates obtained from the global graph periodogram and the proposed local graph periodogram, respectively. Both estimates are computed from the same dataset in the first Monte Carlo trial, with the proposed estimator using a window with median $N_{\mathrm{eff},j}(s)=8$.

As shown in the figures, the global estimate cannot capture the node-dependent structure because it is constant across nodes at each frequency. In contrast, the proposed estimate recovers the broad transition from low-frequency-dominated power near the left side of the graph to high-frequency-dominated power near the right side. It also captures the node-dependent magnitude and the frequency-dependent sign of the cross-spectrum. Nevertheless, some local discrepancies relative to the true spectra persist in both graphs, reflecting bias due to localization and sampling variability arising from the finite number of independent copies.

To quantify overall estimation performance, including both sampling variability and bias, we define the trial-level error for either estimator by
\begin{equation} \label{eq:sim_error}
    \mathrm{Err}^{[b]}(\hat P)=
\frac{\sum_{j=1}^n\sum_{\ell=1}^n
\|\hat P^{[b]}(j,\lambda_\ell)-P(j,\lambda_\ell)\|_F^2}
{\sum_{j=1}^n\sum_{\ell=1}^n\|P(j,\lambda_\ell)\|_F^2}, \qquad b=1,\ldots, B.
\end{equation}
For the global method based on graph stationarity, $\hat P^{[b]}(j,\lambda_\ell)$ is replaced by $\bar{I}_{\mc{G}, R}^{[b]} (\lambda_\ell)$ at every node. \Cref{tab:simul_spectral_error} summarizes the resulting mean estimation errors across the stationary and node-dependent settings. When $\eta=0$, the global estimator yields smaller errors than the proposed estimator across all three window choices on both graphs. In this setting, the spectral matrix is constant across nodes, so node localization is unnecessary and introduces bias due to frequency leakage. In contrast, when $\eta=0.5$ and $1$, the proposed estimator yields smaller errors than the global estimator across all three window choices on both graphs. These results demonstrate the benefit of accounting for node-dependent power and cross-spectral structure in these nonstationary settings.

\begin{table}[!t]\centering\small
\caption{Mean relative squared Frobenius errors $\mathrm{Err}^{[b]}$ in (\ref{eq:sim_error}), averaged over $B=200$ trials with $R=400$ copies. Parentheses contain Monte Carlo standard errors. The three proposed-estimator columns correspond to windows with median $N_{\mathrm{eff},j}(s)$ equal to 4, 8, and 12, respectively.}
\vspace{-3mm}
\label{tab:simul_spectral_error}
\begin{tabular}{lc rrrr}\toprule
&&&\multicolumn{3}{c}{Proposed}\\
Graph & $\eta$ & Global & Window 4 & Window 8 & Window 12\\\midrule
Path & 0 & 0.0075 (0.00007) & 0.0123 (0.00007) & 0.0081 (0.00005) & 0.0077 (0.00005) \\
 & 0.5 & 0.0797 (0.00012) & 0.0125 (0.00008) & 0.0091 (0.00006) & 0.0111 (0.00006) \\
 & 1 & 0.2311 (0.00023) & 0.0130 (0.00007) & 0.0119 (0.00006) & 0.0207 (0.00007) \\
\midrule
Irregular & 0 & 0.0078 (0.00007) & 0.0196 (0.00009) & 0.0107 (0.00006) & 0.0088 (0.00005) \\
 & 0.5 & 0.0594 (0.00010) & 0.0258 (0.00010) & 0.0204 (0.00007) & 0.0225 (0.00006) \\
 & 1 & 0.1717 (0.00017) & 0.0435 (0.00011) & 0.0475 (0.00010) & 0.0606 (0.00010) \\
\bottomrule\end{tabular}\end{table}

\begin{figure}[!t]
    \centering
    \includegraphics[width=0.95\linewidth]{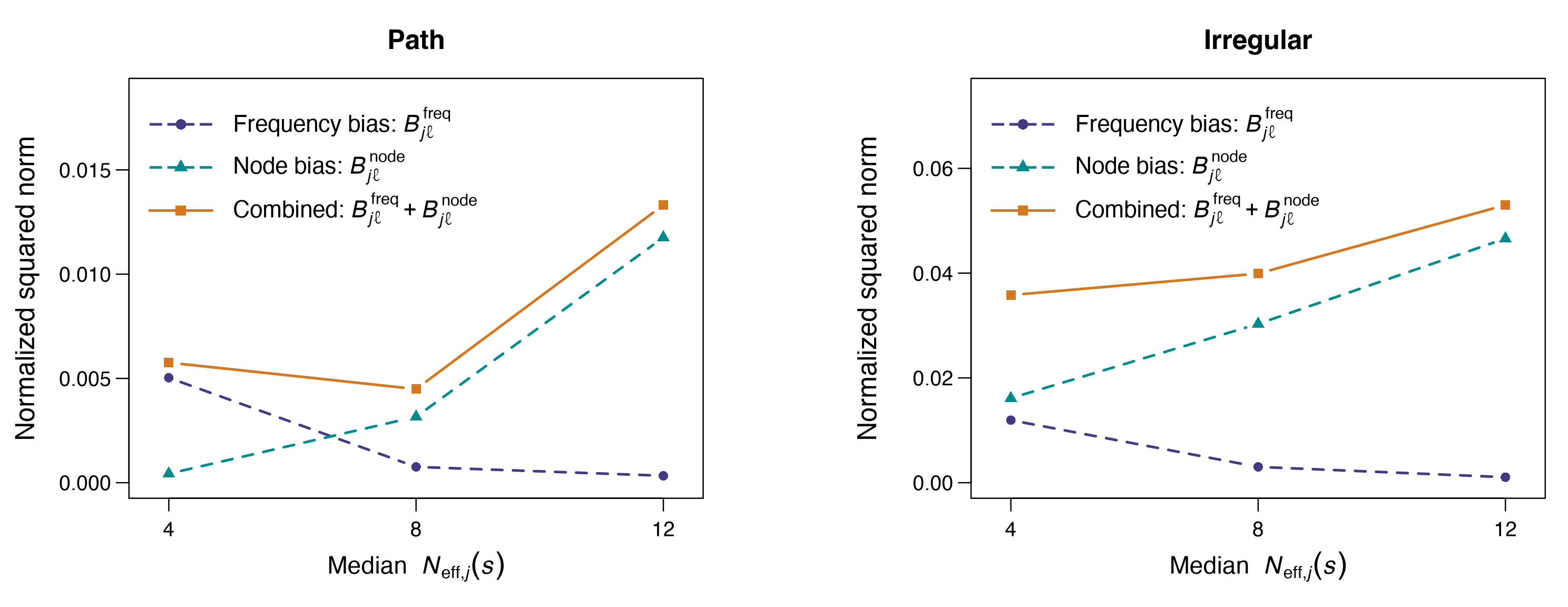}
    \vspace{-3mm}
    \caption{Effect of the localization window on estimator bias for $\eta=1$.}
    \label{fig:localization_tradeoff_compact}
\end{figure}

To examine bias separately from sampling variability, \Cref{fig:localization_tradeoff_compact} shows how the frequency-leakage bias, the node-variation bias, and their combined bias vary with the localization window for $\eta=1$. The bias components are computed directly from the known simulation model. Specifically, for each matrix quantity $U_{j\ell} \in \{B_{j\ell}^{\mathrm{freq}},\, B_{j\ell}^{\mathrm{node}},\, B_{j\ell}^{\mathrm{freq}}+B_{j\ell}^{\mathrm{node}}\}$, the vertical axis reports $\sum_{j,\ell}\|U_{j\ell}\|_F^2/\sum_{j,\ell}\|P(j,\lambda_\ell)\|_F^2$. The combined quantity includes the cross term between the two bias components and is therefore not simply the sum of their squared norms.

In both graphs, widening the window reduces the squared norm of the frequency-leakage bias component but increases that of the node-variation bias component. The reduction in frequency-leakage bias therefore comes at the cost of greater node-variation bias, as wider windows combine information from nodes whose transfer matrices differ from that of the target node. Among the three window choices, the normalized squared norm of the combined bias is smallest at median $N_{\mathrm{eff},j}(s) = 8$ on the path graph and 4 on the irregular graph, consistent with the total-error comparison at $\eta = 1$ in \Cref{tab:simul_spectral_error}. Thus, widening the window does not necessarily reduce the magnitude of the combined bias, because the reduction in frequency-leakage bias can be offset by an increase in node-variation bias. Nevertheless, the differences in the normalized squared norm of the combined bias across the three window choices are modest on both graphs.

\subsection{Application to Task fMRI Data} \label{sec:application}
We analyze task-based functional magnetic resonance imaging (fMRI) data from the Human Connectome Project (HCP) using the general linear model (GLM) coefficient estimates provided by \citet{ito2020cortical}. The original HCP data are available at \url{http://www.humanconnectomeproject.org}. These coefficients represent task-related regional response amplitudes, estimated by fitting a general linear model to task regressors generated by convolving condition-specific task timings with the canonical hemodynamic response function. 

We analyze $n=180$ left-hemisphere cortical regions defined by the multimodal parcellation of \citet{glasser2016multi} and grouped into 12 functional networks following \citet{ji2019mapping}. We construct an undirected, weighted graph using symmetrized 6-nearest-neighbor connections based on geodesic distances on the cortex. At each node, the $p=24$ variables represent conditions across seven task domains, with signal values corresponding to GLM coefficient estimates. We use the exploratory cohort of $R=176$ unrelated participants from \citet{ito2020cortical}. Excluding related individuals supports our modeling assumption that participant-level graph signals are independent realizations of a common multivariate graph process. Before analysis, we center the GLM coefficients at each node across participants and scale them separately for each task condition. Details of the functional networks, task conditions, graph construction, and preprocessing are provided in Appendix~\ref{app:further_pca}.

For spectral estimation, we choose $s$ for the localization windows in (\ref{eq:heat-kernel-window}) such that $\operatorname{median}_{j=1,\ldots,n}N_{\mathrm{eff},j}(s)=8$. We examine the dependence between task conditions using a node-varying extension of the squared graph coherence defined by \citet{Kim2025cross}. For task conditions $a$ and $b$, we estimate the squared graph coherence at node $j$ and graph frequency $\lambda_\ell$ by
\[
\widehat{\operatorname{coh}}_{ab}^{\,2}(j,\lambda_\ell)
=
\frac{|\hat P_{ab}(j,\lambda_\ell)|^2}
{\hat P_{aa}(j,\lambda_\ell)\hat P_{bb}(j,\lambda_\ell)},
\]
provided that both diagonal entries in the denominator are positive. This quantity ranges from 0 to 1 and measures the strength of the linear association between the localized graph Fourier coefficients of the two conditions across participants. For a fixed graph, as $R\to\infty$, this estimator converges in probability to the corresponding squared population correlation obtained by replacing $\hat P(j,\lambda_\ell)$ with $M_w(j,\lambda_\ell)$ in the above expression, provided both population variances are positive. On growing graphs, the conditions of \Cref{thm:gg-consistency}\ref{part:gg-uniform} ensure uniform consistency for the squared graph coherence defined by $P(j,\lambda_\ell)$ over $\mathcal S_n$, provided $P_{aa}$ and $P_{bb}$ are uniformly bounded away from zero.

\begin{figure}[!t]
    \centering
    \includegraphics[width=0.85\linewidth]{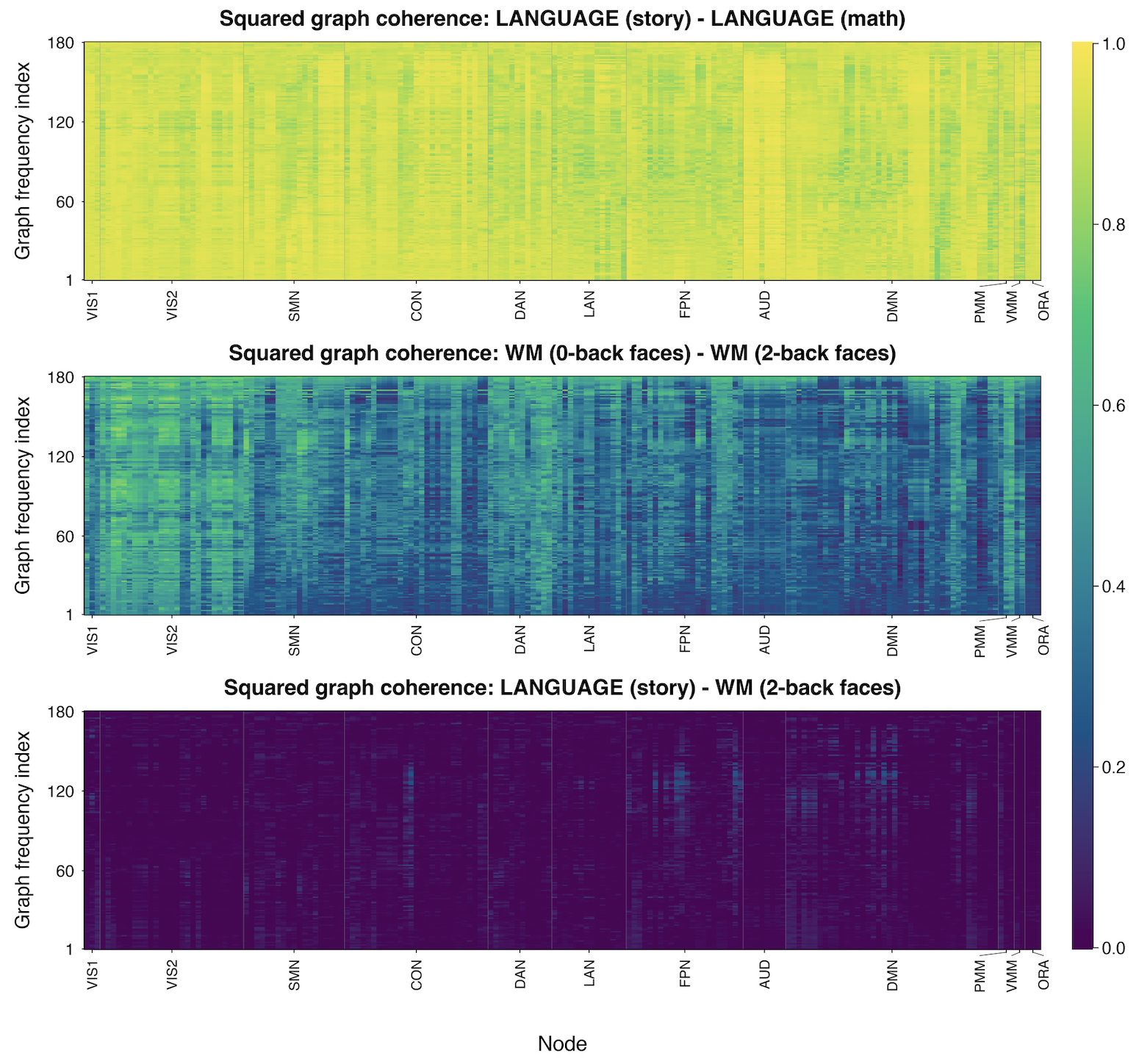}
   \vspace{-3mm}
    \caption{Estimated node-varying squared graph coherence between the story and math conditions of the language task (top), the 0-back and 2-back face conditions of the working-memory task (middle), and the story and 2-back face conditions (bottom). Nodes are grouped by functional network.}
    \label{fig:condition_coherence_v5}
\end{figure}

To illustrate associations within and across task domains, we consider three pairs of language and working-memory conditions. In the language task, participants either listen to short stories and answer comprehension questions (story) or listen to arithmetic problems and select the correct answer (math). In the working-memory task, the 0-back faces condition requires participants to identify a prespecified target face, whereas the 2-back faces condition requires them to identify whether the current face matches the one presented two trials earlier. We examine story--math and 0-back faces--2-back faces as within-task pairs, and story--2-back faces as a cross-task pair.

\Cref{fig:condition_coherence_v5} shows distinct patterns for these three pairs. Story and math (top) show high estimated squared graph coherence across most nodes and graph frequencies. Both conditions involve listening to spoken material, which may partly explain their strong association. Coherence between story and 2-back faces (bottom) is generally low, indicating weaker linear associations across participants. This weaker association may partly reflect the different processes involved in understanding spoken stories and remembering and comparing faces. For the two working-memory conditions (middle), estimated coherence varies across cortical regions and graph frequencies. Both conditions use face stimuli but differ in working-memory load. In an HCP study using a different cortical parcellation, \citet{etzel2020pattern} found that similarity of activity patterns in visual regions more strongly reflected stimulus category, whereas in frontoparietal regions it more strongly reflected memory load. This distinction may help explain why coherence is relatively higher in the visual networks (VIS1 and VIS2), particularly VIS2, than in the frontoparietal network (FPN).

\section{Node-Frequency Principal Component Analysis}
\label{sec:pca}
As an application of the proposed spectral framework, we introduce node-frequency principal component analysis to summarize the local second-order structure of multivariate graph processes. This analysis relies on the eigendecomposition of $P(j,\lambda_\ell)$. A related spectral PCA approach for locally stationary multivariate time series was developed by \citet{ombao2006time}.

For each node $j$ and graph frequency $\lambda_\ell$, write
\[
P(j,\lambda_\ell)
=
Q(j,\lambda_\ell)
\mr{T}(j,\lambda_\ell)
Q(j,\lambda_\ell)^\top,
\]
where $\mr{T}(j,\lambda_\ell)=
\operatorname{diag}
\left(
\tau_1(j,\lambda_\ell),\ldots,
\tau_p(j,\lambda_\ell)
\right)$ with eigenvalues $\tau_1(j,\lambda_\ell)\ge\cdots\ge
\tau_p(j,\lambda_\ell)\ge0$. The $k$th column of $Q(j,\lambda_\ell)$, denoted $q_k(j,\lambda_\ell)$, is the eigenvector corresponding to $\tau_k(j,\lambda_\ell)$, and these eigenvectors form an orthonormal basis. This eigendecomposition exists because $P(j,\lambda_\ell)=D(j,\lambda_\ell)D(j,\lambda_\ell)^\top$ is real, symmetric, and positive semidefinite. The leading eigenvectors describe the dominant linear combinations of the $p$ component graph signals at a given node-frequency location, while the corresponding eigenvalues quantify the amount of local spectral variation explained by these directions.

Following the spectral formulation of \citet{ombao2006time}, we define the node-frequency spectrum of the $k$th principal component as $\tau_k(j,\lambda_\ell)$ for the specified node-varying filter representation. For data analysis, we obtain an estimate $\hat P(j,\lambda_\ell)$ from the observed graph signals and compute its eigendecomposition. The resulting eigenvector $\hat{q}_k(j,\lambda_\ell)$ and eigenvalue $\hat{\tau}_k(j,\lambda_\ell)$ approximate the $k$th local principal direction and the corresponding spectrum, respectively.

For a fixed graph, $\hat P(j,\lambda_\ell)$ converges to $M_w(j, \lambda_\ell)$; thus, the population counterparts of these empirical quantities are the eigenvectors and eigenvalues of $M_w(j, \lambda_\ell)$. Their interpretation as approximations to the principal directions and spectra of $P(j,\lambda_\ell)$ depends on the discrepancy between $M_w(j, \lambda_\ell)$ and $P(j,\lambda_\ell)$, as bounded in \Cref{prop:local-periodogram}. For an individual principal direction, the approximation also depends on the separation of the corresponding eigenvalue of $P(j,\lambda_\ell)$ from the other eigenvalues.

For growing graphs, under the conditions of \Cref{thm:gg-consistency}\ref{part:gg-uniform}, Weyl's inequality gives uniform consistency of $\hat\tau_k(j,\lambda_\ell)$ over $\mathcal S_n$. If the gap between $\tau_k(j,\lambda_\ell)$ and the other eigenvalues of $P(j,\lambda_\ell)$ is uniformly bounded away from zero, the Davis--Kahan theorem \citep[Corollary~1]{yu2015useful} gives uniform consistency of $\hat q_k(j,\lambda_\ell)$ up to sign. Both the eigenvalue and eigenvector estimation errors satisfy the same uniform rate bound as the spectral matrix estimator in \Cref{thm:gg-consistency}\ref{part:gg-uniform}.

This PCA construction provides a downstream application of the proposed spectral framework for summarizing multivariate node-frequency dependence. When $P(j,\lambda_\ell)=P(\lambda_\ell)$ for all nodes $j$, the eigendecomposition no longer depends on the node index, and the PCA formulation reduces to the graph frequency-domain PCA for stationary graph processes developed by \citet{kim2024principal}.

\begin{figure}[!t]
    \centering
    \includegraphics[width=0.9\linewidth]{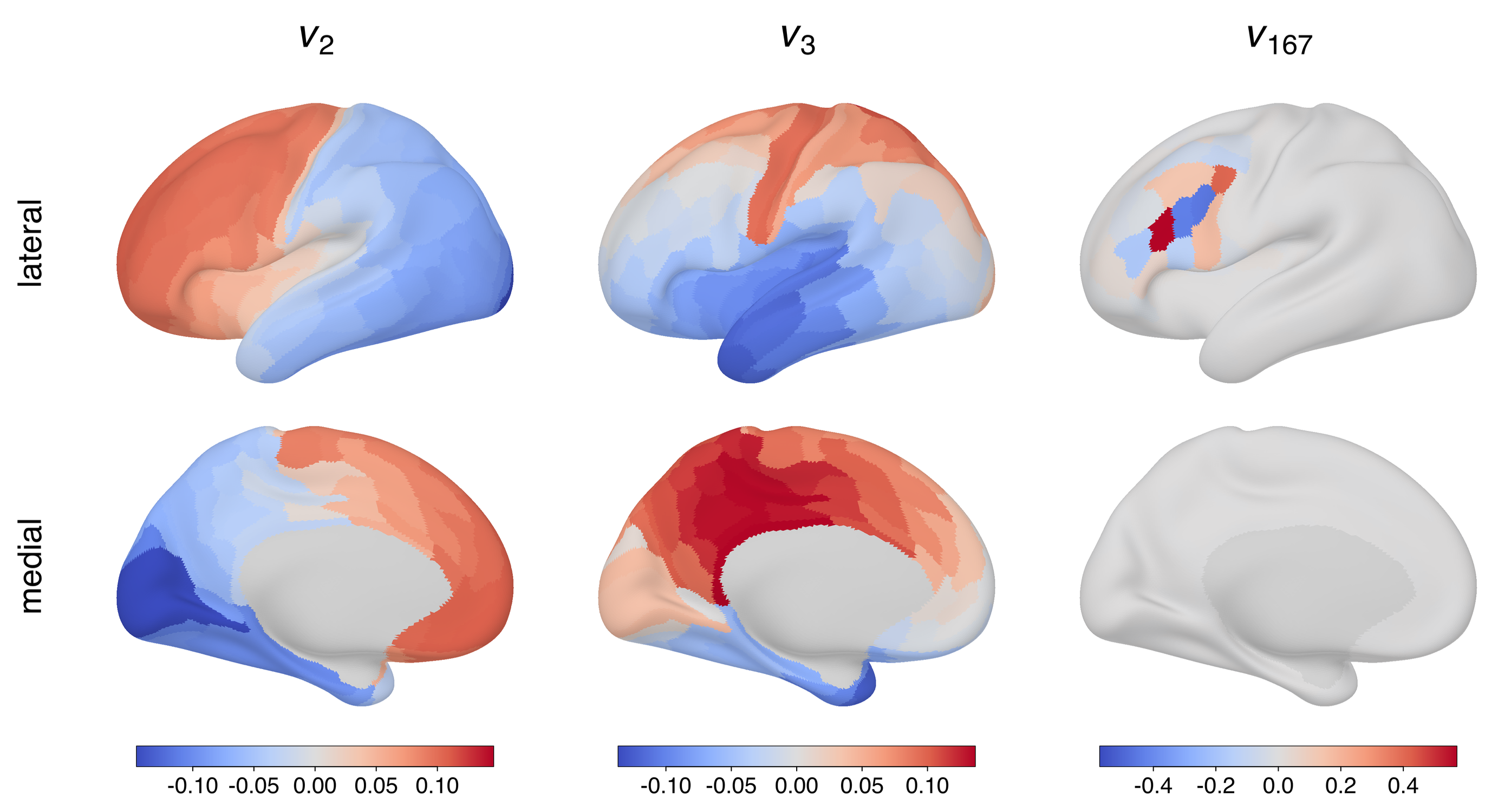}
    \vspace{-3mm}
    \caption{Selected graph Fourier modes $v_2$, $v_3$, and $v_{167}$ of the brain network. The top and bottom rows show lateral and medial views of the left hemisphere, respectively. Colors represent the entries of each eigenvector at the corresponding brain regions.}
    \label{fig:brain_modes}
\end{figure}

We briefly illustrate the proposed node-frequency PCA using the task fMRI data described in \Cref{sec:application}. \Cref{fig:brain_modes} shows three graph Fourier modes selected to illustrate interpretable spatial patterns across the brain at different graph frequencies. The low-frequency modes $v_2$ and $v_3$ exhibit broad anterior--posterior and approximate superior--inferior contrasts, respectively, whereas the high-frequency mode $v_{167}$ is concentrated in lateral frontal regions, with opposite signs across neighboring regions. We examine the node-frequency PCA results at $\lambda_2$ and $\lambda_{167}$ to illustrate the analysis at low and high graph frequencies.

\begin{figure}[!t]
    \centering
    \includegraphics[width=0.98\linewidth]{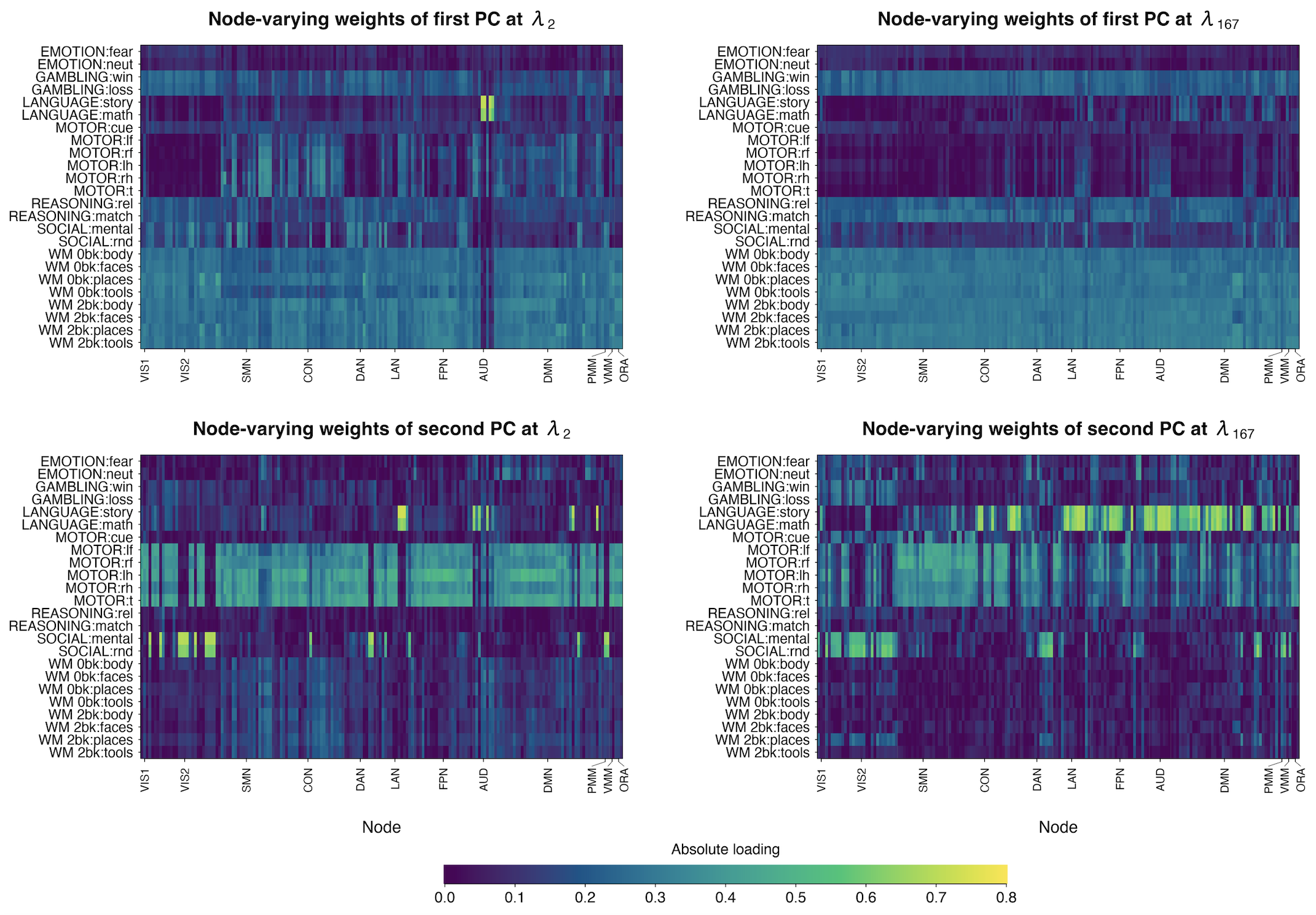}
    \vspace{-3mm}
    \caption{Absolute node-varying weights of the first principal component, $|\hat{q}_1(j,\lambda_\ell)|$ (top), and the second principal component, $|\hat{q}_2(j,\lambda_\ell)|$ (bottom), at $\lambda_2$ (left) and $\lambda_{167}$ (right). Rows within each panel correspond to task conditions, and columns correspond to nodes grouped by functional network.}
    \label{fig:brain_loadings}
\end{figure}

To implement node-frequency PCA, we use the same localization windows as in \Cref{sec:application}, with $\operatorname{median}_{j=1,\ldots,n}N_{\mathrm{eff},j}(s)=8$. \Cref{fig:brain_loadings} shows the absolute estimated loadings $\hat q_1(j,\lambda_\ell)$ and $\hat q_2(j,\lambda_\ell)$ for the first two principal components at $\lambda_2$ and $\lambda_{167}$. For the first component, working-memory (WM) conditions receive relatively large weights across many regions at both frequencies. At $\lambda_2$, a distinct pattern emerges in a subset of AUD nodes, with language conditions receiving particularly large weights. At $\lambda_{167}$, the language weights at these nodes decrease, while WM conditions become more prominent. For the second component, motor conditions receive relatively large weights across many nodes at $\lambda_2$, while social-cognition conditions are prominent at some visual-network nodes. At $\lambda_{167}$, language conditions receive particularly large weights across several regions, whereas motor conditions remain prominent at many SMN nodes. These results illustrate how node-frequency PCA summarizes differences in task-condition contributions to the leading principal directions across cortical regions and graph frequencies. Additional spectral summaries and localization-window sensitivity analyses are provided in Appendix~\ref{app:further_pca}.

\section{Concluding Remarks}
In this paper, we formulated multivariate locally stationary graph processes using node-varying graph filters and developed a node-frequency spectral framework. The framework extends stationary graph-process models to accommodate node-varying spectral structure. We proposed a local graph periodogram, constructed from multiple independent realizations, to estimate the node-frequency spectral matrix. 
We derived separate finite-graph bounds on frequency-leakage bias and node-variation bias. For a fixed graph and window, increasing the number of independent realizations reduces sampling error while leaving both bias components unchanged. For heat-kernel windows, we also provided sufficient conditions under which both bias components vanish uniformly over a specified set of node-frequency pairs as the graph grows. These conditions imply asymptotic uniqueness of the spectral matrix on the same set.
Under an additional uniform fourth-moment bound, we established mean-square consistency and derived convergence rates for the proposed estimator as both the graph size and the number of independent realizations increase. For Gaussian inputs, we further established uniform consistency under a suitable growth condition on the number of realizations. Our simulation study evaluated spectral-matrix estimation in stationary and node-dependent settings and examined how the choice of localization window affects estimation accuracy. An analysis of task fMRI data demonstrated node-frequency coherence between task conditions. As an application of the framework, we introduced node-frequency principal component analysis and demonstrated its use on the same data.

We conclude with three directions for future research. One is to develop data-driven procedures for constructing localization windows. A second is to investigate the asymptotic properties of the proposed estimator as the number of pseudo-realizations constructed from a single realization increases, accounting for the dependence among them. This is particularly relevant when multiple independent realizations are difficult to obtain. A third is to extend the growing-graph asymptotic results to node-varying filters whose polynomial degree increases with the graph size.

\section*{Acknowledgement}
This research was supported by the National Research Foundation of Korea (NRF) funded by the Korea government (MSIT) (RS-2026-25471513; RS-2026-25468563), and by the Basic Science Research Program through the NRF grant funded by the Ministry of Education (RS-2021-NR060140).

Data were provided in part by the Human Connectome Project, WU-Minn Consortium (Principal Investigators: David Van Essen and Kamil Ugurbil; 1U54MH091657) funded by the 16 NIH Institutes and Centers that support the NIH Blueprint for Neuroscience Research; and by the McDonnell Center for Systems Neuroscience at Washington University.

\begin{appendices}
\renewcommand{\thesection}{\Alph{section}}

\numberwithin{equation}{section}
\numberwithin{figure}{section}
\numberwithin{table}{section}
\numberwithin{theorem}{section}
\numberwithin{assumption}{section}
\numberwithin{lemma}{section}

\section{Proof of Proposition~\ref{prop:local-periodogram}}
\label{app:prop-proof}
We first bound the frequency-leakage bias.
Since $\sum_{m=1}^n K_j(\ell,m)=1$, we have
\[
B_{j\ell}^{\mathrm{freq}}
=\sum_{m=1}^n K_j(\ell,m)
\{P(j,\lambda_m)-P(j,\lambda_\ell)\}.
\]
By the triangle inequality and the definitions in (\ref{eq:spectral-spread}) and (\ref{eq:spectral-variation}), \begin{align*}
\|B_{j\ell}^{\mathrm{freq}}\|_F
&\le \sum_{m=1}^n K_j(\ell,m)
\|P(j,\lambda_m)-P(j,\lambda_\ell)\|_F\\
&\le \mc{L}_P\sum_{m=1}^n
K_j(\ell,m)|\lambda_m-\lambda_\ell| =\mc{L}_P\Delta_{j\ell}^{\mathrm{freq}}.
\end{align*}

We next bound the node-variation bias. To this end, we derive a node-wise representation of the process. For each component $a=1,\ldots,p$, the node-varying filter model gives
\[
X_a^{(r)}
=
\sum_{b=1}^p \mr{H}_{ab}^{\mathrm{nv}}\epsilon_b^{(r)},
\qquad
\mr{H}_{ab}^{\mathrm{nv}} = \sum_{k=0}^{n-1}
\operatorname{diag} \bigl(c_{k,ab}^{(1)},\ldots,c_{k,ab}^{(n)}\bigr)L^k.
\]
Since $L=V\Lambda V^\top$, we have
\[
L^k\epsilon_b^{(r)}
=
\sum_{m=1}^n
\lambda_m^k v_m
\tilde{\epsilon}_b^{(r)}(\lambda_m),
\qquad
\tilde{\epsilon}_b^{(r)}(\lambda_m)
=
v_m^\top\epsilon_b^{(r)}.
\]
Here, $L^0=\mathrm{I}_n$ and $\lambda_m^0=1$, including when $\lambda_m=0$. Evaluating at an arbitrary node $q$ therefore yields
\begin{align*}
X_a^{(r)}(q)
&=
\sum_{b=1}^p\sum_{k=0}^{n-1}
c_{k,ab}^{(q)}
\bigl(L^k\epsilon_b^{(r)}\bigr)(q)\\
&=
\sum_{b=1}^p\sum_{k=0}^{n-1}
c_{k,ab}^{(q)}
\sum_{m=1}^n
\lambda_m^k v_m(q)
\tilde{\epsilon}_b^{(r)}(\lambda_m)\\
&= \sum_{m=1}^n v_m(q) \sum_{b=1}^p d_{ab}^{(q)}(\lambda_m) \tilde{\epsilon}_b^{(r)}(\lambda_m),
\end{align*}
where
$
d_{ab}^{(q)}(\lambda_m) = \sum_{k=0}^{n-1}c_{k,ab}^{(q)}\lambda_m^k.
$

Define the vectors
\[
\begin{aligned}
X^{(r)}(q)
&=\bigl(X_1^{(r)}(q),\ldots,
X_p^{(r)}(q)\bigr)^\top,\\
\tilde{\epsilon}^{(r)}(\lambda_m)
&=\bigl(\tilde{\epsilon}_1^{(r)}(\lambda_m),\ldots,
\tilde{\epsilon}_p^{(r)}(\lambda_m)\bigr)^\top.
\end{aligned}
\]
Collecting the componentwise identities gives
\begin{equation}
\label{eq:node-frequency-representation}
X^{(r)}(q) = \sum_{m=1}^n v_m(q)D(q,\lambda_m) \tilde{\epsilon}^{(r)}(\lambda_m).
\end{equation}
The zero-mean white graph processes satisfy
$
E[\epsilon_b^{(r)}]=0,
$ and 
$
E\!\left[
\epsilon_b^{(r)}\epsilon_c^{(r)\top}
\right]
=
\mathbf{1}_{\{b=c\}}\mathrm{I}_n.
$
Consequently, orthonormality of the graph Fourier basis implies
$
E\!\left[
\tilde{\epsilon}_b^{(r)}(\lambda_m)
\tilde{\epsilon}_c^{(r)}(\lambda_{m'})
\right]
=
\mathbf{1}_{\{b=c\}}v_m^\top v_{m'}
=
\mathbf{1}_{\{b=c\}}\mathbf{1}_{\{m=m'\}}.
$
Equivalently,
\begin{equation}
\label{eq:innovation-frequency-covariance}
E\!\left[
\tilde{\epsilon}^{(r)}(\lambda_m)
\tilde{\epsilon}^{(r)}(\lambda_{m'})^\top
\right]
=
\mathbf{1}_{\{m=m'\}}\mathrm{I}_p.
\end{equation}

Now fix a node-frequency pair $(j,\ell)$ and write
$
D_{jq,m}^{\mathrm{diff}} = D(q,\lambda_m)-D(j,\lambda_m).
$
By the definition of the localized coefficient and (\ref{eq:node-frequency-representation}),
\begin{align} \label{eq:z_r_appendix}
Z^{(r)}(j,\ell)
= \sum_{q=1}^n \psi_{j,\ell}(q)X^{(r)}(q)
=
\sum_{m=1}^n
\left[
\sum_{q=1}^n
\psi_{j,\ell}(q)v_m(q)D(q,\lambda_m)
\right]
\tilde{\epsilon}^{(r)}(\lambda_m).
\end{align}
Substituting
$D(q,\lambda_m)=D(j,\lambda_m)+D_{jq,m}^{\mathrm{diff}}$
into the inner sum gives
\begin{align*}
\sum_{q=1}^n
\psi_{j,\ell}(q)v_m(q)D(q,\lambda_m)
=
\left[
\sum_{q=1}^n\psi_{j,\ell}(q)v_m(q)
\right]D(j,\lambda_m)
+
\sum_{q=1}^n
\psi_{j,\ell}(q)v_m(q)D_{jq,m}^{\mathrm{diff}}.
\end{align*}
Define
$
\gamma_j(\ell,m)
=
v_m^\top\psi_{j,\ell}
$
and 
$
\mathcal E_{j\ell m}
=
\sum_{q=1}^n
\psi_{j,\ell}(q)v_m(q)D_{jq,m}^{\mathrm{diff}}.
$
Then, from (\ref{eq:z_r_appendix}),
\begin{equation*}
Z^{(r)}(j,\ell)
=
\sum_{m=1}^n
A_{j\ell m}
\tilde{\epsilon}^{(r)}(\lambda_m),
\qquad
A_{j\ell m}
=
\gamma_j(\ell,m)D(j,\lambda_m)
+
\mathcal E_{j\ell m}.
\end{equation*}

Using (\ref{eq:innovation-frequency-covariance}), we obtain
\begin{align*}
M_w(j,\lambda_\ell) = E\!\left[I_{\mc{G}}^{(r)}(j,\lambda_\ell)\right]
&=
E\!\left[
Z^{(r)}(j,\ell)Z^{(r)}(j,\ell)^\top
\right]\\
&=
\sum_{m=1}^n\sum_{m'=1}^n
A_{j\ell m}
E\!\left[
\tilde{\epsilon}^{(r)}(\lambda_m)
\tilde{\epsilon}^{(r)}(\lambda_{m'})^\top
\right]
A_{j\ell m'}^\top\\
&=
\sum_{m=1}^n A_{j\ell m}A_{j\ell m}^\top.
\end{align*}
Expanding each product and recalling that
$P(j,\lambda_m)=D(j,\lambda_m)D(j,\lambda_m)^\top$
gives
\[
M_w(j,\lambda_\ell) =
\sum_{m=1}^n K_j(\ell,m)P(j,\lambda_m)
+
B_{j\ell}^{\mathrm{node}},
\]
where $K_j(\ell,m)=|\gamma_j(\ell,m)|^2$, $\sum_{m=1}^n K_j(\ell,m)P(j,\lambda_m)=P_w^{\mathrm{mix}}(j,\lambda_\ell)$ and
\begin{align*}
B_{j\ell}^{\mathrm{node}}
=
\sum_{m=1}^n
\Big[
\gamma_j(\ell,m)
D(j,\lambda_m)\mathcal E_{j\ell m}^\top +\gamma_j(\ell,m)
\mathcal E_{j\ell m}D(j,\lambda_m)^\top
+\mathcal E_{j\ell m}\mathcal E_{j\ell m}^\top
\Big].
\end{align*}
In particular, if the transfer matrices are identical across nodes, then $\mathcal E_{j\ell m}=0$ for all $m$, so that $B_{j\ell}^{\mathrm{node}}=0$ and $M_w(j,\lambda_\ell)=P_w^{\mathrm{mix}}(j,\lambda_\ell)$.

It remains to bound $B_{j\ell}^{\mathrm{node}}$.
Let $d_{ab,m}=\bigl(d_{ab}^{(1)}(\lambda_m), \ldots, d_{ab}^{(n)}(\lambda_m) \bigr)^\top$ and $f_{j\ell m}=\psi_{j,\ell}\odot v_m-\gamma_j(\ell,m)e_j$, where $e_j$ denotes the $j$th standard basis vector in $\mathbb{R}^n$. Then, $[\mathcal E_{j\ell m}]_{ab} = f_{j\ell m}^\top d_{ab,m}$. Since $f_{j\ell m}$ is orthogonal to the constant vector, the Cauchy--Schwarz inequality in the Laplacian eigenbasis gives 
\begin{equation*}
    \lvert f_{j\ell m}^\top d_{ab,m} \rvert^2
\le(f_{j\ell m}^\top L^\dagger f_{j\ell m})(d_{ab,m}^\top L d_{ab,m}),
\end{equation*}
where $L^\dagger$ is the Moore--Penrose pseudoinverse of $L$. Summing over entries and graph frequencies gives
\begin{equation} \label{eq:r1_ineq}
    \sum_m\| \mathcal E_{j\ell m} \|_F^2
\le\sum_m (f_{j\ell m}^\top L^\dagger f_{j\ell m})\sum_{a,b}d_{ab,m}^\top L d_{ab,m}
=:r_{1,j\ell}^2.
\end{equation}

Let $\phi_{j\ell m} = L^\dagger f_{j\ell m}$. Since $f_{j\ell m}$ is orthogonal to the constant vector, $L\phi_{j\ell m}=f_{j\ell m}$, so
\begin{equation*}
   \mc{E}_{j\ell m} = \frac{1}{2}\sum_{q} \sum_{r} a_{qr}
(\phi_{j\ell m}(q)-\phi_{j\ell m}(r))
\{D(q,\lambda_m)-D(r,\lambda_m)\}.
\end{equation*}
The triangle inequality therefore gives
\begin{equation} \label{eq:r2_ineq}
    \sum_m\|\mc{E}_{j\ell m} \|_F^2\le r_{2,j\ell}^2,
\end{equation}
where $r_{2,j\ell}^2
=\sum_{m=1}^n\left[
\sum_{q}\sum_{r} a_{qr}
|\phi_{j\ell m}(q)-\phi_{j\ell m}(r)|
\|D(q,\lambda_m)-D(r,\lambda_m)\|_F
\right]^2/4$.

Form the $p \times np$ block matrices 
\begin{equation*}
    \Gamma_{j\ell} = \bigl( \gamma_j(\ell,1)D(j,\lambda_1) \mid \cdots \mid \gamma_j(\ell,n)D(j,\lambda_n) \bigr), \qquad E_{j\ell} = \bigl( \mc{E}_{j\ell 1} \mid \cdots \mid \mc{E}_{j\ell n} \bigr).
\end{equation*}
Then, $P_w^{\mathrm{mix}}(j,\lambda_\ell) = \Gamma_{j\ell}\Gamma_{j\ell}^\top$ and $B_{j\ell}^{\mathrm{node}} = \Gamma_{j\ell} E_{j\ell}^\top +  E_{j\ell}\Gamma_{j\ell}^\top + E_{j\ell} E_{j\ell}^\top$. Moreover,
\[
\|\Gamma_{j\ell}\|_{\mathrm{op}}
=
\sqrt{\|P_w^{\mathrm{mix}}(j,\lambda_\ell)\|_{\mathrm{op}}},
\qquad
\|E_{j\ell}\|_F^2
=
\sum_{m=1}^n\|\mathcal E_{j\ell m}\|_F^2.
\]
Together with (\ref{eq:r1_ineq}) and (\ref{eq:r2_ineq}), these identities give
\begin{equation*}
    \|B_{j\ell}^{\mathrm{node}}\|_F \le 2\|\Gamma_{j\ell}\|_{\mathrm{op}} \|E_{j\ell} \|_F + \|E_{j\ell} \|_F^2 \le 2 \sqrt{\|P_w^{\mathrm{mix}}(j,\lambda_\ell)\|_{\mathrm{op}}}\,r_{j\ell} + r_{j\ell}^2,
\end{equation*}
where $r_{j\ell} = \min\{r_{1,j\ell}, r_{2,j\ell}\}$. 

To obtain the bound in terms of $\delta$, define $c_{k,ab} =
\bigl(c_{k,ab}^{(1)},\ldots,c_{k,ab}^{(n)}\bigr)^\top$.
Since $d_{ab,m} = \sum_{k=0}^{n-1}\lambda_m^k c_{k,ab}$, the triangle inequality and the graph-smoothness condition give
\begin{align*}
\sqrt{d_{ab,m}^\top Ld_{ab,m}}
=
\|L^{1/2}d_{ab,m}\|_2 \le
\sum_{k=0}^{n-1}
|\lambda_m|^k\|L^{1/2}c_{k,ab}\|_2 \le
b_m\sqrt{\delta},
\end{align*}
where $b_m=\sum_{k=0}^{n-1}|\lambda_m|^k$. Consequently,
\[
\sum_{a=1}^p\sum_{b=1}^p
d_{ab,m}^\top Ld_{ab,m}
\le p^2b_m^2\delta.
\]
It follows from (\ref{eq:r1_ineq}) that
\[
r_{j\ell}^2
\le r_{1,j\ell}^2
\le \chi_{j\ell}^2\delta,
\qquad
\chi_{j\ell} = p\left[ \sum_{m=1}^n b_m^2 f_{j\ell m}^\top L^\dagger f_{j\ell m} \right]^{1/2}.
\]
Therefore,
\begin{align*}
2\sqrt{\|P_w^{\mathrm{mix}}(j,\lambda_\ell)\|_{\mathrm{op}}}\,r_{j\ell}
+r_{j\ell}^2
&\le
2\sqrt{\|P_w^{\mathrm{mix}}(j,\lambda_\ell)\|_{\mathrm{op}}}\,
\chi_{j\ell}\sqrt{\delta}
+\chi_{j\ell}^2\delta\\
&=
C_{1,j\ell}\sqrt{\delta}
+C_{2,j\ell}\delta,
\end{align*}
where
\[
C_{1,j\ell}
=
2\sqrt{\|P_w^{\mathrm{mix}}(j,\lambda_\ell)\|_{\mathrm{op}}}\,\chi_{j\ell},
\qquad
C_{2,j\ell}=\chi_{j\ell}^2.
\]
These constants are finite because the graph is fixed
and connected and all sums are finite.

Finally, applying the triangle inequality to (\ref{eq:decomposition}) gives
\[
\|M_w(j,\lambda_\ell)-P(j,\lambda_\ell)\|_F
\le \|B_{j\ell}^{\mathrm{freq}}\|_F
+\|B_{j\ell}^{\mathrm{node}}\|_F.
\]
Combining the two bounds established above yields the stated bound on the overall bias.

\section{Proofs for Sections~\ref{sec:growing-graph-bias}
and~\ref{sec:gg-rates}}
\label{app:growing-graph-proof}

\subsection*{Proof of \Cref{prop:growing-graph-bias}}

Following \Cref{sec:growing-graph-bias}, we suppress dependence on $n$ and retain the node and frequency indices. In particular, $w_j=w_j^{(s_n)}$, and $(j,\ell)\in\mathcal S_n$ is an arbitrary pair on the graph of size $n$. All constants introduced below are independent of $n$.

By (\ref{eq:decomposition}),
\begin{equation*}
M_w(j,\lambda_\ell)-P(j,\lambda_\ell)
=B_{j\ell}^{\mathrm{freq}}+B_{j\ell}^{\mathrm{node}}.
\end{equation*}
We bound the two components separately using the growing-graph conditions.

\paragraph{Frequency-leakage bias.}
Define
\[
M=M_1\sum_{k=0}^{K}\lambda_\ast^k,
\qquad
G=M_1\sum_{k=1}^{K}k\lambda_\ast^{k-1}.
\]
For $\lambda,\lambda'\in[0,\lambda_\ast]$, condition (\ref{ass:gg-stability}) and the polynomial representation give
\begin{align*}
\|D(q,\lambda)\|_{\mathrm{op}}&\le \sum_{k=0}^{K} \|C_k(q)\|_{\mathrm{op}}\, \lambda^k \le \sum_{k=0}^{K} \|C_k(q)\|_F\, \lambda^k  \le  M_1\sum_{k=0}^{K}\lambda_\ast^k=M,\\
\|D(q,\lambda)-D(q,\lambda')\|_F
& \le \sum_{k=1}^{K} \|C_k(q)\|_F \,|\lambda^k-(\lambda')^k| \le M_1\sum_{k=1}^{K}|\lambda^k-(\lambda')^k|
\le G|\lambda-\lambda'|.
\end{align*}
Here, we used $|\lambda^k-(\lambda')^k|\le k\lambda_\ast^{k-1}|\lambda-\lambda'|$. Expanding the difference of $D(q,\lambda)D(q,\lambda)^\top$ and $D(q,\lambda')D(q,\lambda')^\top$ therefore yields
\[
\begin{aligned}
    \|P(q,\lambda)-P(q,\lambda')\|_F &\le \|(D(q,\lambda)-D(q,\lambda'))D(q,\lambda)^\top\|_F + \| D(q,\lambda')(D(q,\lambda)-D(q,\lambda'))^\top\|_F \\
    &\le \|D(q,\lambda)-D(q,\lambda')\|_F \|D(q,\lambda)\|_{\mathrm{op}} + \|D(q,\lambda')\|_{\mathrm{op}} \| D(q,\lambda)-D(q,\lambda')\|_F \\
    & \le 2MG|\lambda-\lambda'|.
\end{aligned}
\]
Since $P(q,\lambda)$ is differentiable in $\lambda$, the preceding inequality implies that $\|\partial_\lambda P(q,\lambda)\|_F\le 2MG$. Moreover, under (\ref{ass:gg-stability}), \(P(q,\lambda)\) is a polynomial of degree at most \(2K\) with uniformly bounded coefficients. Since \(K\) and \(\lambda_\ast\) are fixed, there exists a constant \(G_2<\infty\), independent of \(n\) and \(q\), such that
$\|\partial_\lambda^2 P(q,\lambda)\|_F\le G_2$ for all \(\lambda\in[0,\lambda_\ast]\). 

A first-order Taylor expansion of $P(j,\lambda_m)$ about $\lambda_\ell$ gives
\[
P(j,\lambda_m)
=
P(j,\lambda_\ell)
+\partial_\lambda P(j,\lambda_\ell)(\lambda_m-\lambda_\ell)
+\mathcal R_m,
\]
where the remainder satisfies
\[
\|\mathcal R_m\|_F
\le \frac{(\lambda_m-\lambda_\ell)^2}{2}
\sup_{\lambda\in[0,\lambda_\ast]}
\|\partial_\lambda^2 P(j,\lambda)\|_F
\le \frac{G_2}{2}(\lambda_m-\lambda_\ell)^2.
\]
Substituting the Taylor expansion into $B_{j\ell}^{\mathrm{freq}} =\sum_{m=1}^n K_j(\ell,m) \{P(j,\lambda_m)-P(j,\lambda_\ell)\}$
and applying the triangle inequality yields
\begin{align}
\label{eq:gg-taylor}
\|B_{j\ell}^{\mathrm{freq}}\|_F
&\le \|\partial_\lambda P(j,\lambda_\ell)\|_F
\left|\sum_{m=1}^n K_j(\ell,m)(\lambda_m-\lambda_\ell)\right|
+\sum_{m=1}^n K_j(\ell,m)\|\mathcal R_m\|_F \notag \\
&\le 2MG\left|\sum_{m=1}^n K_j(\ell,m)(\lambda_m-\lambda_\ell)\right|
+\frac{G_2}{2}\sum_{m=1}^n K_j(\ell,m)(\lambda_m-\lambda_\ell)^2.
\end{align}

We first bound the second sum in (\ref{eq:gg-taylor}). From the following relationship
\begin{equation*}
    (L-\lambda_\ell \mathrm{I}_n)\psi_{j,\ell} = \sum_{m=1}^n \gamma_j(\ell, m) (L-\lambda_\ell \mathrm{I}_n) v_m = \sum_{m=1}^n \gamma_j(\ell, m) (\lambda_m-\lambda_\ell) v_m,
\end{equation*}
$\sum_{m=1}^n K_j(\ell,m)(\lambda_m-\lambda_\ell)^2 = \|(L-\lambda_\ell \mathrm{I}_n)\psi_{j,\ell}\|_2^2$. Consequently, we need to bound $\|(L-\lambda_\ell \mathrm{I}_n)\psi_{j,\ell}\|_2$. Let $\mathcal W_j=\operatorname{diag}(w_j)$. Then, $\mc{W}_j\, v_\ell = w_j \odot v_\ell$ and $\psi_{j,\ell} = \mc{W}_j\, v_\ell / \| \mc{W}_j\, v_\ell \|_2$. Since $Lv_\ell=\lambda_\ell v_\ell$,
\begin{equation}
\label{eq:gg-commutator}
(L-\lambda_\ell \mathrm{I}_n)\mathcal W_jv_\ell
=(L\mathcal W_j-\mathcal W_jL)v_\ell.
\end{equation}
We have 
\begin{equation*}
\begin{aligned}
    [L\mathcal W_j v_\ell]_q &= d_q w_j(q) v_\ell(q) - \sum_{r=1}^{n}a_{qr}w_j(r) v_\ell(r), \\
    [\mathcal W_j L v_\ell]_q &=  w_j(q) \left\{d_q v_\ell(q) - \sum_{r=1}^{n}a_{qr} v_\ell(r)\right\},
\end{aligned}
\end{equation*}
where $d_q=\sum_{r=1}^{n}a_{qr}$ denotes the weighted degree at node $q$. Then, by Cauchy--Schwarz inequality,
\[
\begin{aligned}
    \left| \left[(L\mathcal W_j-\mathcal W_jL)v_\ell\right]_q \right|^2
&=\left|\sum_{r=1}^{n}a_{qr}\{w_j(q)-w_j(r)\}v_\ell(r)\right|^2 \\
& \le  \left(\sum_{r=1}^{n}a_{qr} \right) \times \left( \sum_{r=1}^{n} a_{qr} \{w_j(q)-w_j(r)\}^2v_\ell(r)^2\right) \\
& \le d_q\|v_\ell\|_\infty^2
\sum_{r=1}^{n}a_{qr}\{w_j(q)-w_j(r)\}^2.
\end{aligned}
\]
Summing over $q$, using $\max_qd_q\le\lambda_n\le\lambda_\ast$, and applying the Laplacian quadratic-form identity yields
\begin{equation}
\label{eq:final_ineq}
    \|(L\mathcal W_j-\mathcal W_jL)v_\ell\|_2^2
\le2\lambda_\ast\|v_\ell\|_\infty^2w_j^\top Lw_j.
\end{equation}
Using (\ref{eq:final_ineq}), (\ref{eq:gg-window-energy}), and (\ref{eq:gg-kappa}), we obtain
\begin{align}
\label{eq:gg-residual-bound}
\|(L-\lambda_\ell \mathrm{I}_n)\psi_{j,\ell}\|_2^2 = \frac{\|(L\mathcal W_j-\mathcal W_jL)v_\ell\|_2^2}{\|w_j \odot v_\ell\|_2^2}
&\le2\lambda_\ast\kappa_{j\ell}
\frac{w_j^\top Lw_j}{\|w_j\|_2^2}\le2\lambda_\ast M_2\frac{\kappa_{j\ell}}{s_n}.
\end{align}

We now bound the first term in (\ref{eq:gg-taylor}). Using the spectral decomposition of $L$, the identity in (\ref{eq:gg-commutator}), and the symmetry of $a_{qr}$, we obtain
\begin{align*}
\sum_{m=1}^n K_j(\ell,m)(\lambda_m-\lambda_\ell)
&=\psi_{j,\ell}^\top(L-\lambda_\ell\mathrm{I}_n)\psi_{j,\ell}\\
&=\frac{\sum_{q,r}a_{qr} w_j(q)\{w_j(q)-w_j(r)\}v_\ell(q)v_\ell(r)}
{\|w_j\odot v_\ell\|_2^2}\\
&=\frac{\sum_{q,r}a_{qr}\{w_j(q)-w_j(r)\}^2v_\ell(q)v_\ell(r)}
{2\|w_j\odot v_\ell\|_2^2},
\end{align*}
where the last equality follows by interchanging $q$ and $r$ and averaging the two expressions. Thus, by (\ref{eq:gg-kappa}) and (\ref{eq:gg-window-energy}),
\begin{equation}
\label{eq:gg-signed-bound}
\left|\sum_m K_j(\ell,m)(\lambda_m-\lambda_\ell)\right|
\le \kappa_{j\ell}\frac{w_j^\top Lw_j}{\|w_j\|_2^2}
\le M_2\frac{\kappa_{j\ell}}{s_n}.
\end{equation}
Combining (\ref{eq:gg-signed-bound}) and (\ref{eq:gg-residual-bound}) gives
\begin{equation}
\label{eq:gg-frequency-sharp}
\|B_{j\ell}^{\mathrm{freq}}\|_F
\le M_2(2MG+\lambda_\ast G_2)\frac{\kappa_{j\ell}}{s_n}.
\end{equation}

\paragraph{Node-variation bias.}
Using the notation of Appendix~\ref{app:prop-proof}, write
\[
\mathcal E_{j\ell m}
=\sum_{q=1}^{n}\psi_{j,\ell}(q)v_m(q)
\{D(q,\lambda_m)-D(j,\lambda_m)\}.
\]
For each coefficient order $k$, define the matrix-valued graph signal and its graph Fourier coefficients by
\begin{align*}
F_{k,j\ell}(q)&=\psi_{j,\ell}(q)\{C_k(q)-C_k(j)\},\\
\tilde F_{k,j\ell}(\lambda_m)&=\sum_{q=1}^{n}v_m(q)F_{k,j\ell}(q).
\end{align*}
The polynomial representation gives
\[
\mathcal E_{j\ell m}
=\sum_{k=0}^{K}\lambda_m^k\tilde F_{k,j\ell}(\lambda_m).
\]
Minkowski's inequality and entrywise Parseval identities imply
\begin{align}
\label{eq:gg-parseval}
\left(\sum_{m=1}^{n}\|\mathcal E_{j\ell m}\|_F^2\right)^{1/2}
&\le\sum_{k=0}^{K}
\left(\sum_{m=1}^{n}\lambda_m^{2k}\|\tilde F_{k,j\ell}(\lambda_m)\|_F^2\right)^{1/2}\notag\\
&\le\sum_{k=0}^{K}\lambda_\ast^k
\left[\sum_{q=1}^{n}|\psi_{j,\ell}(q)|^2
\|C_k(q)-C_k(j)\|_F^2\right]^{1/2}.
\end{align}
By definition of $\kappa_{j\ell}$,
\begin{equation*}
|\psi_{j,\ell}(q)|^2
=\frac{w_j(q)^2v_\ell(q)^2}{\|w_j\odot v_\ell\|_2^2}
\le\kappa_{j\ell}\frac{w_j(q)^2}{\|w_j\|_2^2}.
\end{equation*}
Hence condition (\ref{ass:gg-coefficient-variation}) gives, for every $k=0,\ldots,K$,
\[
\sum_{q=1}^{n}|\psi_{j,\ell}(q)|^2\|C_k(q)-C_k(j)\|_F^2
\le M_3\frac{\kappa_{j\ell}s_n}{\nu_n^2}.
\]
Let $Q=\sum_{k=0}^{K}\lambda_\ast^k$. Since $K$ and $\lambda_\ast$ are fixed, $Q$ is independent of $n$. For the block matrix
$E_{j\ell}=(\mathcal E_{j\ell 1}\mid\cdots\mid\mathcal E_{j\ell n})$,
(\ref{eq:gg-parseval}) now yields
\begin{equation*}
\|E_{j\ell}\|_F
=\left(\sum_{m=1}^{n}\|\mathcal E_{j\ell m}\|_F^2\right)^{1/2}
\le Q\sqrt{M_3}\frac{\sqrt{\kappa_{j\ell}s_n}}{\nu_n}.
\end{equation*}
Moreover,
\[
\|P_w^{\mathrm{mix}}(j,\lambda_\ell)\|_{\mathrm{op}}
\le\sum_{m=1}^{n}|\gamma_j(\ell,m)|^2\|D(j,\lambda_m)\|_{\mathrm{op}}^2
\le M^2.
\]
The block-matrix argument in Appendix~\ref{app:prop-proof} therefore gives
\begin{align}
\label{eq:gg-node-bound}
\|B_{j\ell}^{\mathrm{node}}\|_F
&\le2\sqrt{\|P_w^{\mathrm{mix}}(j,\lambda_\ell)\|_{\mathrm{op}}}
\,\|E_{j\ell}\|_F+\|E_{j\ell}\|_F^2\notag\\
&\le2MQ\sqrt{M_3}\frac{\sqrt{\kappa_{j\ell}s_n}}{\nu_n}
+Q^2M_3\frac{\kappa_{j\ell}s_n}{\nu_n^2}.
\end{align}

Finally, combining $M_w(j,\lambda_\ell)-P(j,\lambda_\ell)
=B_{j\ell}^{\mathrm{freq}}+B_{j\ell}^{\mathrm{node}}$, (\ref{eq:gg-frequency-sharp}), and (\ref{eq:gg-node-bound}) proves (\ref{eq:gg-bias-bound}). For example, one may take
\[
C=M_2(2MG+\lambda_\ast G_2)+2MQ\sqrt{M_3}+Q^2M_3,
\]
which does not depend on $n$. The constant $C$ depends only on $\lambda_\ast$, $M_1$, $M_2$, $M_3$, $K$, and $p$, so (\ref{eq:gg-bias-bound}) holds with the same $C$ for every $(j,\ell)\in\mathcal S_n$. Since $\kappa_{j\ell}\le\bar\kappa_n$ on $\mathcal S_n$, taking the supremum gives
\[
\sup_{(j,\ell)\in\mathcal S_n}\|M_w(j,\lambda_\ell)-P(j,\lambda_\ell)\|_F
\le C\left\{
\frac{\bar\kappa_n}{s_n}
+\frac{\sqrt{\bar\kappa_n s_n}}{\nu_n}
+\frac{\bar\kappa_n s_n}{\nu_n^2}
\right\}.
\]
Under (\ref{eq:gg-scale-conditions}), the first and third terms tend to zero, as does the second term, which is the square root of the third. This proves the claimed uniform bias convergence.

\subsection*{Proof of \Cref{cor:gg-uniqueness}}
For each pair of components $a,b$,
\[
[M_w(j,\lambda_\ell)]_{ab}
=\psi_{j,\ell}^\top E[X_aX_b^\top]\psi_{j,\ell}.
\]
By assumption, the two node-varying filter representations yield the same covariance matrix of $\operatorname{vec}(X)$ and hence the same covariance blocks $E[X_aX_b^\top]$. Since the same atoms $\psi_{j,\ell}$ are used for both representations, they yield the same $M_w(j,\lambda_\ell)$. By the triangle inequality,
\begin{align*}
\|P(j,\lambda_\ell)-P'(j,\lambda_\ell)\|_F
&\le\|P(j,\lambda_\ell)-M_w(j,\lambda_\ell)\|_F +\|M_w(j,\lambda_\ell)-P'(j,\lambda_\ell)\|_F.
\end{align*}
Both terms vanish uniformly over $\mathcal S_n$ by \Cref{prop:growing-graph-bias}.

\subsection*{A sufficient condition for (\ref{ass:gg-fourth})}
Under (\ref{ass:gg-stability}), condition (\ref{ass:gg-fourth}) holds if the entries $\epsilon_b(q)$ of the white-noise inputs in (\ref{eq:locally-stationary-multivariate-graph-filter}) are independent across nodes and components, and have uniformly bounded fourth moments.

To see this, stack the inputs in one realization into $\xi=(\epsilon_1^\top,\ldots,\epsilon_p^\top)^\top\in\mathbb R^{np}$ and let $m_4=\sup_n\max_{1\le i\le np}E|\xi_i|^4<\infty$,
where $\xi_i$ denotes the $i$th entry of $\xi$. The entries are centered and have unit variance. For a fixed component $a$ and pair $(j,\ell)$, we have
\[
Z_a^{(1)}(j,\ell)
=\psi_{j,\ell}^\top X_a^{(1)}
=\sum_{b=1}^p
\psi_{j,\ell}^\top\mr{H}_{ab}^{\mathrm{nv}}\epsilon_b
=\rho^\top\xi,
\]
where $\rho\in\mathbb R^{np}$ is a vector whose $b$th
block is $(\mr{H}_{ab}^{\mathrm{nv}})^\top\psi_{j,\ell}$. By (\ref{ass:gg-stability}) and the submultiplicativity
of the operator norm,
\[
\|\mr{H}_{ab}^{\mathrm{nv}}\|_{\mathrm{op}}
\le \sum_{k=0}^K
\max_{1\le q\le n}|c_{k,ab}^{(q)}|
\|L^k\|_{\mathrm{op}}
\le M_1\sum_{k=0}^K\lambda_\ast^k=M.
\]
Since $\|\psi_{j,\ell}\|_2=1$, we have $\|\rho\|_2^2\le pM^2$. Independence gives
\[
E(\rho^\top\xi)^4
=\sum_i \rho_i^4 E\xi_i^4+6\sum_{i<i'}\rho_i^2\rho_{i'}^2
\le \max\{m_4,3\}\|\rho\|_2^4.
\]
Finally, $\|Z^{(1)}(j,\ell)\|_2^4\le p\sum_{a=1}^p|Z_a^{(1)}(j,\ell)|^4$. Taking expectations gives (\ref{ass:gg-fourth}) with $M_4=p^4 M^4\max\{m_4,3\}$.

\subsection*{Proof of \Cref{thm:gg-consistency}}

\paragraph{Part~\ref{part:gg-mse}.}
Independence across realizations and $E[\hat P(j,\lambda_\ell)]=M_w(j,\lambda_\ell)$ give
\begin{align*}
E\|\hat P(j,\lambda_\ell)-P(j,\lambda_\ell)\|_F^2
&=\frac{1}{R_n}E\left\|I_{\mc G}^{(1)}(j,\lambda_\ell)-M_w(j,\lambda_\ell)\right\|_F^2+\|M_w(j,\lambda_\ell)-P(j,\lambda_\ell)\|_F^2.
\end{align*}
The expectation in the first term is bounded by
$E\left\|I_{\mc G}^{(1)}(j,\lambda_\ell)\right\|_F^2
=E\|Z^{(1)}(j,\ell)\|_2^4\le M_4$.
By (\ref{eq:gg-scale-conditions}), we have
$\bar\kappa_n s_n/\nu_n^2\to0$. Thus, for all sufficiently
large $n$ and all $(j,\ell)\in\mathcal S_n$,
\[
\frac{\kappa_{j\ell}s_n}{\nu_n^2}
\le \frac{\sqrt{\kappa_{j\ell}s_n}}{\nu_n}.
\]
It follows from (\ref{eq:gg-bias-bound}) that
\[
\|M_w(j,\lambda_\ell)-P(j,\lambda_\ell)\|_F^2
\le 2C^2\left\{
\frac{\kappa_{j\ell}^2}{s_n^2}
+4\frac{\kappa_{j\ell}s_n}{\nu_n^2}
\right\}.
\]
Combining the sampling error and squared bias bounds
and taking the supremum over $\mathcal S_n$ yields
\begin{align*}
&\sup_{(j,\ell)\in\mathcal S_n}
E\|\hat P(j,\lambda_\ell)-P(j,\lambda_\ell)\|_F^2\le \frac{M_4}{R_n}
+2C^2\left\{
\frac{\bar\kappa_n^2}{s_n^2}
+4\frac{\bar\kappa_n s_n}{\nu_n^2}
\right\}=O\left(\frac{1}{R_n}
+\frac{\bar\kappa_n^2}{s_n^2}
+\frac{\bar\kappa_n s_n}{\nu_n^2}\right)
\longrightarrow 0.
\end{align*}
For any deterministic sequence $(j_n,\ell_n)\in\mathcal S_n$, applying Markov's inequality to $\|\hat P(j_n,\lambda_{\ell_n})-P(j_n,\lambda_{\ell_n})\|_F^2$
gives the stated convergence rate.

\paragraph{Part~\ref{part:gg-uniform}.}
For independent standard Gaussian inputs, the preceding fourth-moment argument applies with $m_4=3$. Thus, (\ref{ass:gg-fourth}) holds with $M_4=3p^4M^4$. Each $Z_a^{(r)}(j,\ell)$ is centered Gaussian with variance $\|\rho\|_2^2\le pM^2$, where $\rho$ is the coefficient vector for component $a$ defined above.

We first derive a concentration bound for each entry of
$\hat P(j,\lambda_\ell)-M_w(j,\lambda_\ell)$. To this end, for either choice of sign, let $Y_r=Z_a^{(r)}(j,\ell)\pm Z_b^{(r)}(j,\ell)$. Then $Y_r$ is centered Gaussian with variance
$\sigma^2=\operatorname{Var}(Y_r)\le 4pM^2$.
The moment-generating function of $Y_r^2$ and a Taylor
expansion at $u=0$ yield
\[
\log E\exp\{u(Y_r^2-\sigma^2)\}
=-u\sigma^2-\frac12\log(1-2u\sigma^2)
\le Cu^2
\]
for sufficiently small $|u|$. Since $\sigma^2$ is uniformly bounded, the constant $C>0$ can be chosen independently of $n$ and $(j,\ell)$. Applying the exponential Markov inequality with
$u=\pm t/(2C)$ and using independence across realizations yields, for sufficiently small $t>0$,
\[
\Pr\left(
\left|\frac{1}{R_n}\sum_{r=1}^{R_n}Y_r^2-\sigma^2\right|>t
\right)
\le 2\exp\{-R_nt^2/(4C)\}.
\]

Applying this bound to both choices of sign with threshold $2t$ and using the polarization identity $4xy=(x+y)^2-(x-y)^2$ together with a union bound gives
\[
\Pr\left(
\left|[\hat P(j,\lambda_\ell)-M_w(j,\lambda_\ell)]_{ab}\right|>t
\right)
\le 4\exp\{-R_nt^2/C\}.
\]
Since $\|B\|_F\le p\max_{a,b}|B_{ab}|$ for any
$p\times p$ matrix $B$, a union bound over all entries
and all node-frequency pairs in $\mathcal S_n$ gives
\[
\Pr\left(\sup_{(j,\ell)\in\mathcal S_n}
\|\hat P(j,\lambda_\ell)-M_w(j,\lambda_\ell)\|_F>t\right)
\le 4p^2|\mathcal S_n|\exp(-cR_nt^2)
\]
for some $c>0$. This step requires no independence
among the estimates at different node-frequency pairs.

Taking $t$ to be a sufficiently large multiple of
$\sqrt{\log(2|\mathcal S_n|)/R_n}$, which tends to zero
by assumption, yields
\[
\sup_{(j,\ell)\in\mathcal S_n}
\|\hat P(j,\lambda_\ell)-M_w(j,\lambda_\ell)\|_F
=O_P\left(\sqrt{\frac{\log(2|\mathcal S_n|)}{R_n}}\right).
\]
Combining this with the uniform bias bound in \Cref{prop:growing-graph-bias} proves the stated result.

\subsection*{Verification of Example~\ref{ex:gg-path}}
\paragraph{Condition (\ref{ass:gg-stability}).}
Let $\theta_\ell=(\ell-1)\pi/n$ for $\ell=1,\ldots,n$. The unit-weight path graph has graph frequencies $\lambda_\ell=2-2\cos\theta_\ell$, and the corresponding eigenvectors have entries $v_\ell(q)$ proportional to $\cos\{(q-1/2)\theta_\ell\}$. These formulas can be verified directly by substituting them into the Laplacian eigenvalue equation $Lv_\ell=\lambda_\ell v_\ell$ at the interior nodes and the two endpoints. In particular, $\lambda_n\le4$. The functions $F_k$ are bounded on $[0,1]$, so (\ref{ass:gg-stability}) holds.

\paragraph{Conditions (\ref{ass:gg-window-energy})
and (\ref{ass:gg-coefficient-variation}).}
The eigenvector formula above gives
$\|v_\ell\|_\infty^2\le 2/n$. Moreover, since
$\sin x\ge 2x/\pi$ for $x\in[0,\pi/2]$,
\[
\lambda_\ell
=4\sin^2(\theta_\ell/2)
\ge 4(\ell-1)^2/n^2.
\]
Thus, for $1\le s_n\le n^2$, the spectral expansion of
$w_j$ gives
\begin{align*}
\max_q w_j(q)
&\le \sum_{\ell=1}^n
e^{-s_n\lambda_\ell}\|v_\ell\|_\infty^2\\
&\le \frac{2}{n}\sum_{k=0}^{n-1}e^{-4s_nk^2/n^2} \\
&\le \frac{2}{n}\left\{
1+\int_0^\infty e^{-4s_nx^2/n^2}\,dx
\right\}\\
&=\frac{2}{n}+\frac{\sqrt{\pi}}{2\sqrt{s_n}}
\le Cs_n^{-1/2},
\end{align*}
where the last inequality follows from $s_n\le n^2$. Here and below, $c$ and $C$ denote positive constants independent of $n$, $j$, and $\ell$ whose values may change from line to line.

To obtain a lower bound on $\|w_j\|_2^2$, let $f_j(q)=(q-j)^2$. Direct calculation gives $(-Lf_j)(q)=2$ at the interior nodes and $(-Lf_j)(q)=1-2|q-j|\le 1$ at the two endpoints. Thus, $(-Lf_j)(q)\le 2$ for all $q$. Since $f_j(j)=0$ and $e^{-tL}$ has nonnegative entries and row sums equal to one for $t\ge 0$, we have
\[
\sum_q w_j(q)(q-j)^2 = w_j^\top f_j
=e_j^\top e^{-s_nL}f_j
=\int_0^{s_n}e_j^\top e^{-tL}(-Lf_j)\,dt
\le 2 \int_0^{s_n}\sum_{q=1}^n[e^{-tL}]_{jq}\,dt = 2s_n.
\]
Since $w_j(q)\ge 0$ and $\sum_q w_j(q)=1$, the window $w_j$ can be interpreted as a probability mass function over the nodes. Let $\mathcal N_j=\{q:|q-j|\le 2\sqrt{s_n}\}$. By Markov's inequality,
\[
\sum_{q\notin\mathcal N_j}w_j(q)
\le \frac{1}{4s_n}\sum_q w_j(q)(q-j)^2
\le \frac12.
\]
Thus, at least half of the window mass lies in $\mathcal N_j$. Since $|\mathcal N_j|\le 4\sqrt{s_n}+1$, the Cauchy--Schwarz inequality gives
\[
\frac14
\le \left(\sum_{q\in\mathcal N_j}w_j(q)\right)^2
\le |\mathcal N_j|\sum_{q\in\mathcal N_j}w_j(q)^2
\le (4\sqrt{s_n}+1)\|w_j\|_2^2.
\]
Consequently, since $s_n\ge 1$,
\[
\|w_j\|_2^2
\ge \frac{1}{4(4\sqrt{s_n}+1)}
\ge cs_n^{-1/2}
\]
uniformly in $j$.

Using $\lambda e^{-s_n\lambda}\le 1/(es_n)$ for
$\lambda\ge 0$, the spectral expansion also yields
\begin{align*}
w_j^\top Lw_j
=\sum_{\ell=1}^n
\lambda_\ell e^{-2s_n\lambda_\ell}v_\ell(j)^2\le \frac{1}{es_n}e_j^\top e^{-s_nL}e_j = \frac{1}{es_n}w_j(j)
\le Cs_n^{-3/2},
\end{align*}
where the last inequality follows from the preceding upper bound on $\max_q w_j(q)$. Combining these bounds gives
\[
\frac{w_j^\top Lw_j}{\|w_j\|_2^2}
\le \frac{C}{s_n},
\]
which establishes (\ref{ass:gg-window-energy}).

Moreover,
\[
\frac{\sum_q w_j(q)^2(q-j)^2}{\|w_j\|_2^2}
\le \frac{2s_n\max_q w_j(q)}{\|w_j\|_2^2}
\le Cs_n.
\]
By the Lipschitz continuity of $F_k$,
\[
\|C_k(q)-C_k(j)\|_F = \|F_k(x_q)-F_k(x_j)\|_F
\le C|x_q-x_j|
=C\frac{|q-j|}{n-1}.
\]
Consequently,
\[
\max_{0\le k\le K}
\frac{\sum_q w_j(q)^2\|C_k(q)-C_k(j)\|_F^2}
{\|w_j\|_2^2}
\le C\frac{s_n}{n^2},
\]
which establishes (\ref{ass:gg-coefficient-variation})
with $\nu_n=n$.

\paragraph{Uniform boundedness of $\kappa_{j\ell}$.}
For $\ell=1$, the eigenvector is constant across nodes,
so $\kappa_{j1}=1$. For $\ell\in\mathcal I_n\setminus\{1\}$, we have $\theta_0\le\theta_\ell\le\pi-\theta_0$. Let $b_q=\cos\{(q-1/2)\theta_\ell\}$. By the trigonometric addition formulas,
\[
b_q^2+b_{q+1}^2
=1+\cos(2q\theta_\ell)\cos\theta_\ell
\ge 1-\cos\theta_0>0.
\]
Furthermore, the Cauchy--Schwarz inequality gives
\begin{align*}
&\sum_{q=1}^{n-1}|w_j(q)^2-w_j(q+1)^2|\\
&\le
\left\{\sum_{q=1}^{n-1}
(w_j(q)+w_j(q+1))^2\right\}^{1/2}
\left\{\sum_{q=1}^{n-1}
(w_j(q)-w_j(q+1))^2\right\}^{1/2}\\
&\le 2\|w_j\|_2\sqrt{w_j^\top Lw_j}.
\end{align*}
Using $2\min(x,y)=x+y-|x-y|$ and
(\ref{eq:gg-window-energy}), we obtain
\begin{align*}
2\sum_{q=1}^n w_j(q)^2b_q^2
&\ge \sum_{q=1}^{n-1}
\{w_j(q)^2b_q^2+w_j(q+1)^2b_{q+1}^2\}\\
&\ge (1-\cos\theta_0)
\sum_{q=1}^{n-1}\min\{w_j(q)^2,w_j(q+1)^2\}\\
&= (1-\cos\theta_0) \left[\frac12 \sum_{q=1}^{n-1}
\{w_j(q)^2+w_j(q+1)^2\} - \frac12 \sum_{q=1}^{n-1}
|w_j(q)^2-w_j(q+1)^2|\right]\\
&\ge (1-\cos\theta_0)
\left(\frac12-\sqrt{\frac{M_2}{s_n}}\right)
\|w_j\|_2^2.
\end{align*}
Since $s_n\to\infty$, it follows that
\[
\sum_{q=1}^n w_j(q)^2b_q^2\ge c\|w_j\|_2^2
\]
for some $c>0$ and all sufficiently large $n$.
Therefore, by (\ref{eq:gg-kappa}),
\[
\kappa_{j\ell}
=\frac{\max_q|b_q|^2\|w_j\|_2^2}
{\sum_{q=1}^n w_j(q)^2b_q^2}
\le \frac{1}{c},
\]
which establishes $\bar\kappa_n=O(1)$.

With $s_n\asymp n^{2/3}$, $\nu_n=n$, and
$\bar\kappa_n=O(1)$, we have
\[
\frac{\bar\kappa_n}{s_n}=O(n^{-2/3}),
\qquad
\frac{\sqrt{\bar\kappa_n s_n}}{\nu_n}=O(n^{-2/3}).
\]
Thus, (\ref{eq:gg-scale-conditions}) holds. Under (\ref{ass:gg-fourth}) and $R_n\to\infty$, the claimed rate follows from
\Cref{thm:gg-consistency}\ref{part:gg-mse}
and the identity
$P(j_n,\lambda_{\ell_n})
=P_\infty(x_{j_n},\lambda_{\ell_n})$.
If $x_{j_n}\to x$ and $\lambda_{\ell_n}\to\lambda$,
the continuity of $P_\infty$ gives
\[
P_\infty(x_{j_n},\lambda_{\ell_n})
\to P_\infty(x,\lambda).
\]
The triangle inequality then gives convergence in
probability to $P_\infty(x,\lambda)$.

\section{Additional Details and Results for the Task fMRI Analysis}
\label{app:further_pca}
This section provides additional details on the data and analysis settings used in Sections \ref{sec:application} and \ref{sec:pca}, along with supplementary results for node-frequency PCA.

The analysis uses the 180 cortical regions defined by \citet{glasser2016multi}. These regions are assigned to the 12 functional networks of the Cole--Anticevic Brain-wide Network Partition \citep{ji2019mapping}, derived from resting-state functional connectivity: visual 1 (VIS1), visual 2 (VIS2), somatomotor (SMN), cingulo-opercular (CON), dorsal attention (DAN), language (LAN), frontoparietal (FPN), auditory (AUD), default mode (DMN), posterior multimodal (PMM), ventral multimodal (VMM), and orbito-affective (ORA). The 24 task conditions span seven domains: emotion, gambling, language, motor, relational processing, social cognition, and working memory.

For graph construction, we use a symmetrized 6-nearest-neighbor method based on cortical geodesic distances. For connected pairs, the edge weight is given by $a_{ij}=\exp(-d_{ij}^2/d_M^2)$, where $d_{ij}$ is the cortical geodesic distance between nodes $i$ and $j$, and $d_M$ is the median distance over connected pairs. Before analysis, we center the GLM coefficients separately for each region and task condition across participants. For each condition, we then divide the centered coefficients by their root-mean-square across all 180 left-hemisphere regions and 176 participants.

\begin{figure}[!t]
    \centering
    \includegraphics[width=0.95\linewidth]{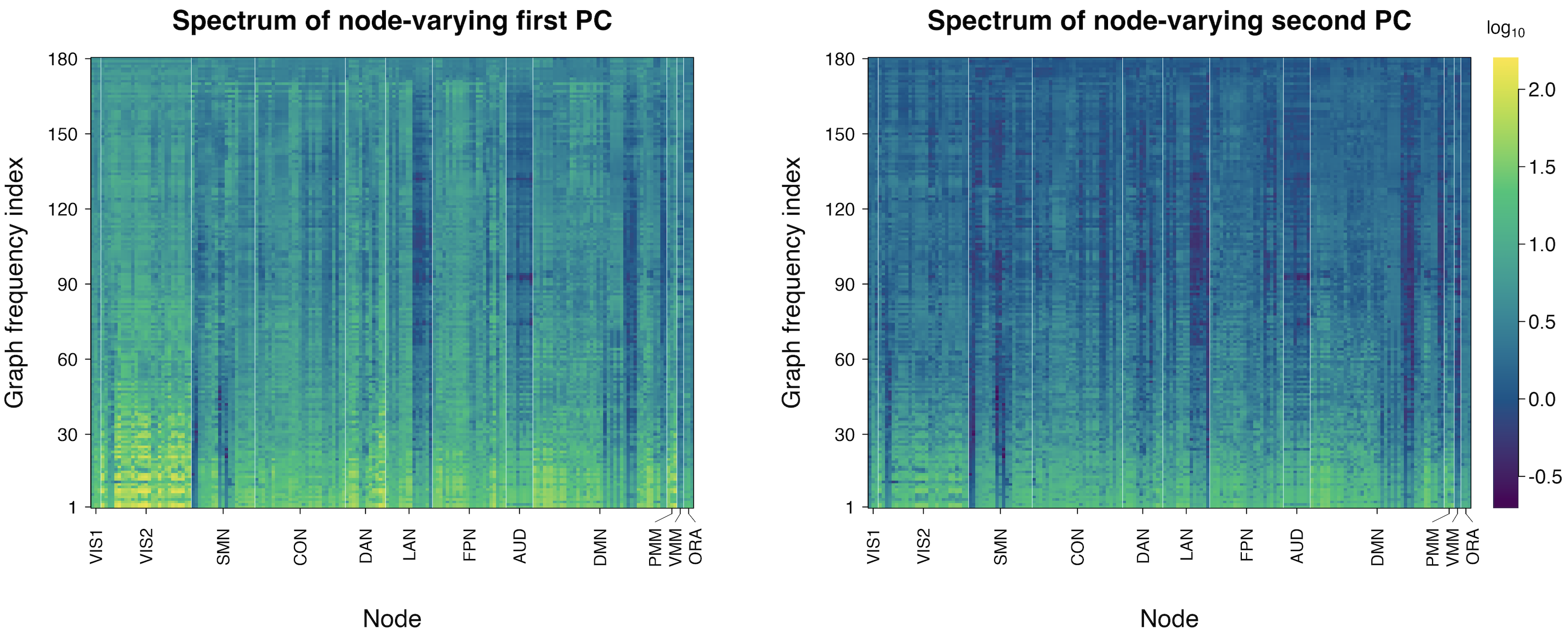}
    \vspace{-3mm}
    \caption{Estimated node-frequency spectra of the first principal component, $\hat{\tau}_1(j,\lambda_\ell)$ (left), and the second principal component, $\hat{\tau}_2(j,\lambda_\ell)$ (right). Colors represent values on a $\log_{10}$ scale.}
    \label{fig:pc_spectrum}
\end{figure}

\Cref{fig:pc_spectrum} shows the estimated node-frequency spectra $\hat\tau_1(j,\lambda_\ell)$ and $\hat\tau_2(j,\lambda_\ell)$ for the first and second principal components on a common logarithmic scale. The spectra vary across cortical regions, with relatively large values at low graph frequencies for many nodes, particularly in the visual networks. These spatial differences do not align consistently with functional network boundaries, indicating heterogeneity both within and across networks. 

We also examine sensitivity to the localization parameter $s$ by setting $\operatorname{median}_{j}N_{\mathrm{eff},j}(s)$ to 4 and 12. The resulting absolute loading maps are broadly similar to those obtained with 8, though some localized differences appear with the wider window. Because a wider window pools information over a larger neighborhood, it may obscure local distinctions, underscoring the importance of choosing a localization scale appropriate to the spatial features of interest.

\end{appendices}

\begingroup
\setlength{\bibsep}{1.2pt}
\bibliographystyle{apalike}
\bibliography{refs}

@article{segarra2017optimal,
  title={Optimal graph-filter design and applications to distributed linear network operators},
  author={Segarra, Santiago and Marques, Antonio G and Ribeiro, Alejandro},
  journal={IEEE Transactions on Signal Processing},
  volume={65},
  number={15},
  pages={4117--4131},
  year={2017},
  publisher={IEEE}
}

@article{ombao2006time,
  title={Time-dependent frequency domain principal components analysis of multichannel non-stationary signals},
  author={Ombao, Hernando and Ho, Moon-ho Ringo},
  journal={Computational Statistics \& Data Analysis},
  volume={50},
  number={9},
  pages={2339--2360},
  year={2006},
  publisher={Elsevier}
}

@article{dahlhaus2000likelihood,
  title={A likelihood approximation for locally stationary processes},
  author={Dahlhaus, Rainer},
  journal={The Annals of Statistics},
  volume={28},
  number={6},
  pages={1762--1794},
  year={2000},
  publisher={Institute of Mathematical Statistics}
}

@incollection{dahlhaus2012locally,
  title={Locally stationary processes},
  author={Dahlhaus, Rainer},
  booktitle={Handbook of Statistics},
  volume={30},
  pages={351--413},
  year={2012},
  publisher={Elsevier}
}

@article{dahlhaus1997fitting,
  title={Fitting time series models to nonstationary processes},
  author={Dahlhaus, Rainer},
  journal={The Annals of Statistics},
  volume={25},
  number={1},
  pages={1--37},
  year={1997},
  publisher={Institute of Mathematical Statistics}
}

@article{dahlhaus2009empirical,
  title={Empirical spectral processes for locally stationary time series},
  author={Dahlhaus, Rainer and Polonik, Wolfgang},
journal={Bernoulli},
  volume={15},
  number={1},
  pages={1--39},
  year={2009}
}

@article{priestley1965evolutionary,
  title={Evolutionary spectra and non-stationary processes},
  author={Priestley, Maurice B},
  journal={Journal of the Royal Statistical Society: Series B (Methodological)},
  volume={27},
  number={2},
  pages={204--229},
  year={1965},
  publisher={Wiley Online Library}
}

@article{canbolat2024locally,
  title={Locally stationary graph processes},
  author={Canbolat, Abdullah and Vural, Elif},
  journal={IEEE Transactions on Signal Processing},
  volume={72},
  pages={2323--2332},
  year={2024},
  publisher={IEEE}
}

@inproceedings{shuman2012windowed,
  title={A windowed graph {F}ourier transform},
  author={Shuman, David I and Ricaud, Benjamin and Vandergheynst, Pierre},
  booktitle={2012 IEEE Statistical Signal Processing Workshop (SSP)},
  pages={133--136},
  year={2012},
  organization={IEEE}
}

@article{Sandryhaila2013discrete,
  title={Discrete signal processing on graphs},
  author={Sandryhaila, Aliaksei and Moura, Jos{\'e} MF},
  journal={IEEE Transactions on Signal Processing},
  volume={61},
  number={7},
  pages={1644--1656},
  year={2013},
  publisher={IEEE}
}

@article{Kim2025cross,
  title={Cross-spectral analysis of bivariate graph signals},
  author={Kim, Kyusoon and Oh, Hee-Seok},
  journal={IEEE Transactions on Pattern Analysis and Machine Intelligence},
  volume={47},
  number={12},
  pages={11141--11151},
  year={2025},
  publisher={IEEE}
}

@article{kim2024principal,
  title={Principal component analysis in the graph frequency domain},
  author={Kim, Kyusoon and Oh, Hee-Seok},
  journal={arXiv preprint arXiv:2410.08422},
  year={2024}
}

@article{kim2025graph,
  title={Graph frequency-domain factor modeling},
  author={Kim, Kyusoon and Oh, Hee-Seok},
  journal={IEEE Transactions on Pattern Analysis and Machine Intelligence},
  volume={48},
  number={3},
  pages={3445--3457},
  year={2026},
  publisher={IEEE}
}

@article{Marques2017,
  title={Stationary graph processes and spectral estimation},
  author={Marques, Antonio G and Segarra, Santiago and Leus, Geert and Ribeiro, Alejandro},
  journal={IEEE Transactions on Signal Processing},
  volume={65},
  number={22},
  pages={5911--5926},
  year={2017},
  publisher={IEEE}
}

@article{thanou2017learning,
  title={Learning heat diffusion graphs},
  author={Thanou, Dorina and Dong, Xiaowen and Kressner, Daniel and Frossard, Pascal},
  journal={IEEE Transactions on Signal and Information Processing over Networks},
  volume={3},
  number={3},
  pages={484--499},
  year={2017},
  publisher={IEEE}
}

@article{stankovic2026vertex,
  title={Vertex-frequency energy distributions},
  author={Stankovi{\'c}, Ljubi{\v{s}}a and Dakovi{\'c}, Milo{\v{s}} and Sejdi{\'c}, Ervin},
  journal={IEEE Signal Processing Letters},
  pages={358--362},
  volume={25},
  number={3},
  year={2018}
}

@article{ito2020cortical,
  title={A cortical hierarchy of localized and distributed processes revealed via dissociation of task activations, connectivity changes, and intrinsic timescales},
  author={Ito, Takuya and Hearne, Luke J and Cole, Michael W},
  journal={NeuroImage},
  volume={221},
  pages={117141},
  year={2020},
  publisher={Elsevier}
}

@article{glasser2016multi,
  title={A multi-modal parcellation of human cerebral cortex},
  author={Glasser, Matthew F and Coalson, Timothy S and Robinson, Emma C and Hacker, Carl D and Harwell, John and Yacoub, Essa and Ugurbil, Kamil and Andersson, Jesper and Beckmann, Christian F and Jenkinson, Mark and others},
  journal={Nature},
  volume={536},
  number={7615},
  pages={171--178},
  year={2016},
  publisher={Nature Publishing Group UK London}
}

@article{ji2019mapping,
  title={Mapping the human brain's cortical-subcortical functional network organization},
  author={Ji, Jie Lisa and Spronk, Marjolein and Kulkarni, Kaustubh and Repov{\v{s}}, Grega and Anticevic, Alan and Cole, Michael W},
  journal={NeuroImage},
  volume={185},
  pages={35--57},
  year={2019},
  publisher={Elsevier}
}

@article{gavili2017shift,
  title={On the shift operator, graph frequency, and optimal filtering in graph signal processing},
  author={Gavili, Adnan and Zhang, Xiao-Ping},
  journal={IEEE Transactions on Signal Processing},
  volume={65},
  number={23},
  pages={6303--6318},
  year={2017},
  publisher={IEEE}
}

@inproceedings{girault2015stationary,
  title={Stationary graph signals using an isometric graph translation},
  author={Girault, Benjamin},
  booktitle={2015 23rd European Signal Processing Conference (EUSIPCO)},
  pages={1516--1520},
  year={2015},
  organization={IEEE}
}

@article{girault2015translation,
  title={Translation on graphs: An isometric shift operator},
  author={Girault, Benjamin and Gon{\c{c}}alves, Paulo and Fleury, {\'E}ric},
  journal={IEEE Signal Processing Letters},
  volume={22},
  number={12},
  pages={2416--2420},
  year={2015},
  publisher={IEEE}
}

@article{dees2019unitary,
  title={Unitary shift operators on a graph},
  author={Dees, Bruno Scalzo and Stankovic, Ljubisa and Dakovic, Milos and Constantinides, Anthony G and Mandic, Danilo P},
  journal={arXiv preprint arXiv:1909.05767},
  year={2019}
}

@incollection{segarra2018statistical,
  title={Statistical graph signal processing: Stationarity and spectral estimation},
  author={Segarra, Santiago and Chepuri, Sundeep Prabhakar and Marques, Antonio G and Leus, Geert},
  booktitle={Cooperative and Graph Signal Processing},
  pages={325--347},
  year={2018},
  publisher={Elsevier}
}

@article{kim2025quantile,
  title={Quantile-based fitting for graph signals},
  author={Kim, Kyusoon and Oh, Hee-Seok},
  journal={Statistics and Computing},
  volume={35},
  number={6},
  pages={180},
  year={2025},
  publisher={Springer}
}

@article{etzel2020pattern,
  title={Pattern similarity analyses of frontoparietal task coding: Individual variation and genetic influences},
  author={Etzel, Joset A and Courtney, Ya’el and Carey, Caitlin E and Gehred, Maria Z and Agrawal, Arpana and Braver, Todd S},
  journal={Cerebral Cortex},
  volume={30},
  number={5},
  pages={3167--3183},
  year={2020},
  publisher={Oxford University Press}
}

@book{brockwell1991,
  title={Time Series: Theory and Methods},
  author={Brockwell, Peter J and Davis, Richard A},
  year={1991},
  publisher={Springer},
  address={New York}
}

@article{yu2015useful,
  author = {Yu, Y. and Wang, T. and Samworth, R.~J.},
  year = {2015},
  title = {A useful variant of the {Davis--Kahan} theorem for statisticians},
  journal = {Biometrika},
  volume = {102},
  number = {2},
  pages = {315--323},
  doi = {10.1093/biomet/asv008}
}
\endgroup

\end{document}